\documentclass{revtex4-2}

\usepackage{graphicx}
\usepackage{newtxtext}
\usepackage{newtxmath}
\usepackage{natbib}
\usepackage{booktabs}
\usepackage[inkscapelatex=false]{svg}
\usepackage[colorlinks=true,linkcolor=blue,allcolors=blue
]{hyperref}
\hypersetup{
    colorlinks = true,
    urlcolor   = red,
    citecolor  = blue,
}

\newcommand{\RomanNumeralCaps}[1]

\providecommand\JournalTitle[1]{#1}

\begin{document}

\title{Tunable control of medium properties enhances isolation and detection of bacteria from blood}

\author{Diksha Mall \textsuperscript{a,1}}
\affiliation{Cellular Biophysics Laboratory, Department of Biotechnology, Indian Institute of Technology Madras, Chennai 600036, India}

\author{Subhas Nandy \textsuperscript{a,2}}
\affiliation{Micro Nano Bio Fluidics Unit, Department of Mechanical Engineering,
Indian Institute of Technology Madras, Chennai -- 600036, Tamil Nadu, India}

\author{Richa Karmakar \textsuperscript{*,1}}
\affiliation{Cellular Biophysics Laboratory, Department of Biotechnology, Indian Institute of Technology Madras, Chennai 600036, India}

\author{Ashis K. Sen \textsuperscript{*,2}}
\email{ashis@iitm.ac.in}
\affiliation{Micro Nano Bio Fluidics Unit, Department of Mechanical Engineering,
Indian Institute of Technology Madras, Chennai -- 600036, Tamil Nadu, India}
\hrule

\textsuperscript{a} : equal authorship,\\
\textsuperscript{*} : To whom correspondence should be addressed. E-mail: ashis@iitm.ac.in, rkarmakar@iitm.ac.in

\setlength{\arrayrulewidth}{0.5mm}
\renewcommand{\arraystretch}{1.5}
\setlength{\tabcolsep}{3pt}

{This manuscript was compiled on \today}

\fontsize{10}{11}\selectfont
\maketitle

\section*{Abstract}
Selective isolation and detection of bacteria in blood is challenging owing to the abundance of blood cells which obscures mechanical and electrical signatures of bacterial cells. Here, we demonstrate that engineering the properties of the suspending medium provides a unified strategy for bacterial isolation and detection in a sequential acoustofluidic-electrochemical impedance workflow. During acoustofluidic separation, glycerol-mediated tuning of the host medium modifies the effective acoustic properties of the blood suspension, reducing the acoustic contrast factor of bacteria while retaining a positive contrast factor for red blood cells (RBCs). RBCs therefore undergo strong acoustic-radiation-force-driven migration toward the central pressure node of the microchannel, whereas smaller bacterial cells experience weaker radiation forces and are preferentially transported toward the channel sidewalls by hydrodynamic flow and acoustic streaming. A coupled analytical-numerical model predicts this force balance and guides medium selection, yielding enhancement of device performance to $90\%$ bacterial recovery and $80\%$ purity levels. For detection, an electrical bioimpedance-based model establishes how medium conductivity governs bulk impedance and growth-induced changes at the electrode–electrolyte interface, identifying an intermediate-conductivity regime that balances bacterial proliferation and impedance sensitivity. Combining the two independently optimized processes enables growth-mediated electrochemical impedance detection of acoustically isolated bacteria from blood down to $\sim 10^4$ CFU/mL. Thus, medium-property control provides a physical design principle in which acoustic properties regulate selective cell transport through acoustic contrast-factor tuning, while electrical conductivity governs conversion of bacterial growth into a measurable electrical signal, providing a foundation for label-free bacterial detection in bloodstream infections.

\section{Introduction }
Bloodstream infections remain a major clinical challenge in which rapid identification of bacterial pathogens is critical for timely intervention. Yet bacterial isolation from blood is intrinsically difficult because relatively scarce bacterial cells coexist with a large and heterogeneous population of blood cells that can dominate both physical separation and downstream measurements. Conventional approaches such as centrifugation\cite{bakhtiaridoost_microfluidic_2023,hsieh_gravity_2026,pitt_factors_2020} and chemical lysis\cite{alizadeh_rapid_2017,fothergill_rapid_2013} often require multiple processing steps and may compromise cellular integrity. Microfluidics offers an attractive alternative by enabling continuous, small-volume manipulation and integration with downstream analysis\cite{deliorman_next-generation_2023,chen_application_2019,solanki_emerging_2020}. Among active microfluidic approaches, acoustofluidics provides contactless and label-free manipulation of viable biological cells through acoustic radiation forces and acoustic streaming\cite{nandy_tunable_2025,malik_acoustic_2022,baudoin_acoustic_2020,nandy_programmable_2026,wiklund_acoustofluidics_2012}. Acoustic separation of bacteria from blood exploits their substantial size difference: larger blood cells experience much stronger acoustic radiation forces and can be focused toward an acoustic pressure node, whereas smaller bacteria are more readily transported by the background flow\cite{lapizcoencinas_insulatorbased_2004}. Size, however, does not alone determine acoustic migration. The acoustic radiation force also depends on the acoustic contrast factor, which is governed by the relative density and compressibility of the cell and surrounding medium\cite{van_assche_gradient_2020}. Thus, bacteria can retain a positive acoustic contrast and undergo radiation-force-driven migration, limiting their recovery. The competition among acoustic radiation, hydrodynamic drag, and acoustic streaming becomes particularly important at increased throughput\cite{deshmukh_acoustic_2014,jayakumar_investigation_2022}. Ultrasound-assisted methodologies for separation of bacterial species from blood samples have been demonstrated in previous studies under a wide range of different experimental setups and operating conditions. However, a common drawback associated with methods primarily relying on a single-fluid stream to achieve bacterial separation, has been the low throughput \cite{wu_isolation_2017}. To explain briefly, ultrasound-assisted methods rely on the dominance of acoustic radiation forces over fluid-induced viscous drag forces to redirect the trajectories of larger components of blood namely, RBCs and WBCs, hereby termed as whole-blood components, while smaller constituents like, bacteria and platelets are carried away by the drag forces of the fluid medium along their streamlines. A high-throughput is associated with stronger viscous drag forces, thus making it difficult to effectively migrate the whole-blood components across their streamlines. Common solutions implemented in prior studies have relied on reducing the flow rates to enhance residence times and, in turn, the cross-streamline migration of larger components \cite{li_acoustofluidic_2017}, or implementation of hydrodynamic pre-focusing modules through the introduction of sheath flows \cite{van_assche_gradient_2020}. One common problem encountered in the sheath-flow prefocusing approach is the requirement of multiple high-precision flow pumps to control the flow rates of independent fluid streams; this is further exacerbated by the fact that viscosity gradients associated with the central and side fluid media can lead to hydrodynamic instabilities \cite{rajendran_stability_2023}, which adversely impact the phenomenon of bacterial separation of blood. This calls for methodologies that can assist in enhanced throughput of bacterial isolation from blood while retaining simplicity and dexterity of microfluidic device operation.

This motivated us to investigate whether bacterial separation could be improved without  modifying the acoustic and hydrodynamic field configurations, but by modifying the medium in which the cells are suspended. Because the acoustic contrast factor depends on the properties of both the suspended cell and its surrounding medium, changing medium properties provides a direct means of altering acoustic migration without changing the actuation. In a blood suspension, this tuning must additionally account for the effective properties of the RBC-containing medium. We hypothesized that an appropriate change in medium properties could selectively reduce the acoustic contrast of bacteria while retaining sufficient positive contrast for RBCs. Under this condition, RBCs remain strongly focused toward the channel center, whereas bacteria experience weaker acoustic radiation forces and become increasingly governed by hydrodynamic transport and acoustic streaming. Medium-property tuning therefore provides a distinct route to selective separation by reweighting the competing forces acting on different cell populations rather than simply increasing the acoustic force.

Efficient isolation, however, is only part of bacterial detection. Existing approaches include blood culture, optical growth monitoring, and molecular or immunoassay-based methods such as PCR and ELISA, which can involve long processing times, multiple reagents, or specialized instrumentation and technical expertise \cite{needs_challenges_2020, maurer_rapid_2011, law_rapid_2015, foddai_methods_2020}. Electrochemical impedance spectroscopy (EIS) offers an attractive alternative because it is label-free, reagent-free, and capable of monitoring bacterial growth through electrical changes in the surrounding medium \cite{maalouf_label-free_2007, swami_impedance_2024, gopalakrishnan_rapid_2025}. However, its sensitivity is also coupled to the electrical properties of the medium. High conductivity reduces the bulk impedance and can diminish growth-induced impedance changes, whereas very low conductivity limits the measurement current. The detection medium must therefore provide both a suitable environment for bacterial proliferation and an electrical regime in which the resulting impedance change can be resolved \cite{gopalakrishnan_rapid_2025,swami_impedance_2024}.

Here, we establish medium-property control as a common physical principle linking bacterial isolation and detection in a combined acoustofluidic isolation and electrical impedance-based detection platform. We first develop a model for the effective acoustic properties of RBC-containing suspensions and show how glycerol-mediated tuning modifies the acoustic contrast of RBCs and bacteria. Experiments establish that this tuning enhances bacterial recovery and purity, while preserving bacterial morphology and proliferation. This is followed by optimization of medium electrical conductivity as a governing mechanism for balancing of bacterial proliferation and electrical impedance response of the detection system. Finally, we combine the two independently-optimized stages to achieve electrical impedance-based detection of acoustically isolated bacteria from blood. Together, these results demonstrate that engineering the surrounding medium can provide a unified and potentially generalizable strategy for coupling selective physical separation with sensitive bacterial detection in complex biological fluids.

\begin{figure*}[t]
    \centering
    \includegraphics[width=1\linewidth]{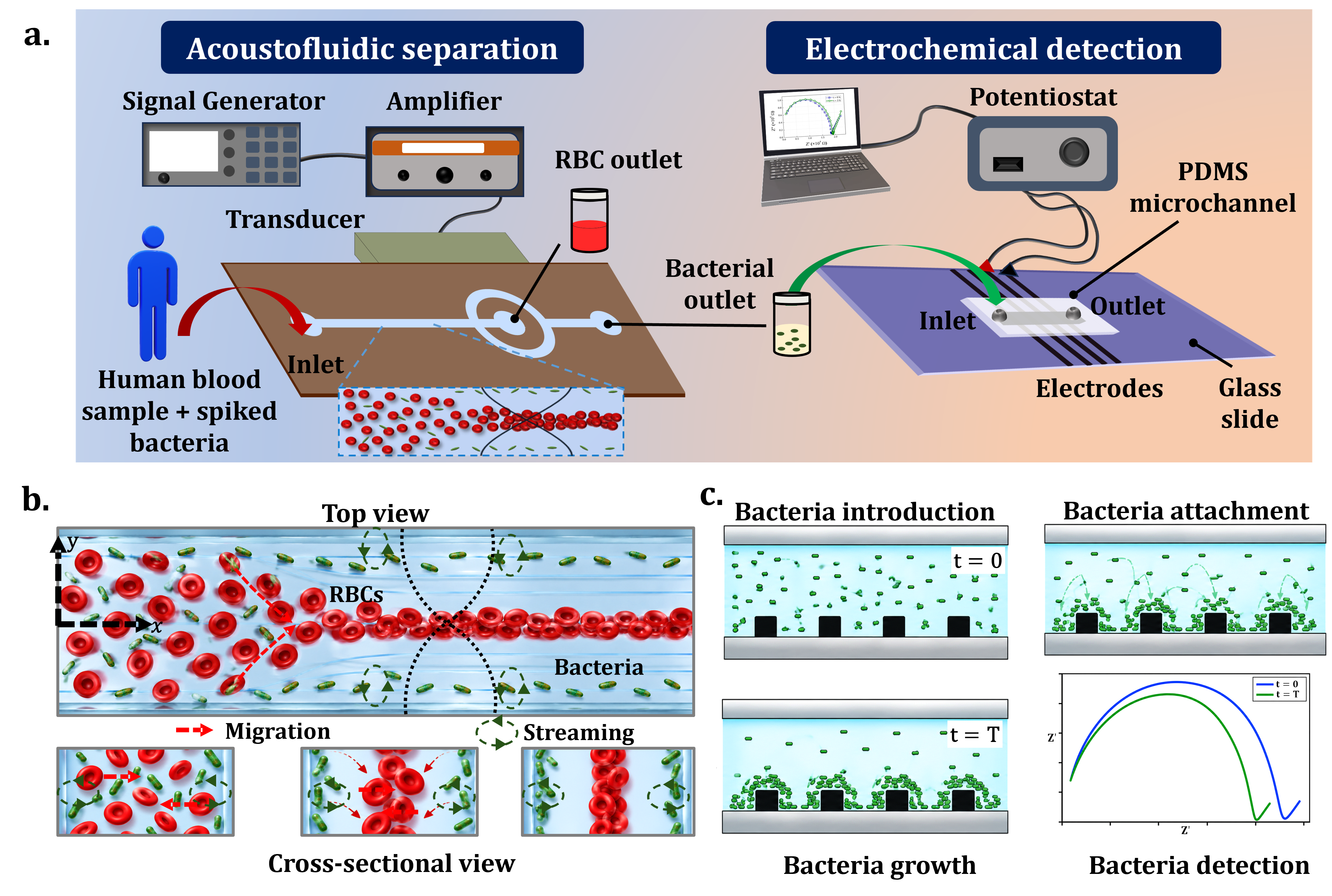}
    \caption{\textbf{Bacterial separation and detection in a sequential acoustofluidic-electrochemical impedance workflow. }(a) Schematic of the two microfluidic devices used for acoustofluidic separation of bacteria from blood followed by electrochemical impedance spectroscopy (EIS) detection. (b) Conceptual illustration of bacterial separation through RBC focusing at the channel-center pressure node and streaming-driven transport of bacteria, enabled by tuning the acoustic contrast factors through the suspending medium. (c) Schematic of bacterial attachment and growth in a medium with controlled electrical conductivity, followed by EIS detection.
    }
    \label{fig1}
\end{figure*}

\section{ Results }
\subsection{Working principle of acoustofluidic recovery and electrochemical impedance-based bacterial detection}

The platform combines two sequential modules: acoustofluidic separation of bacteria from blood followed by electrochemical impedance spectroscopy (EIS) for detection (Fig. \ref{fig1}a, Supplementary Fig. S1). The key concept is to use the surrounding medium as an active control parameter in each module. In the separation module, a half-wave acoustic standing field focuses the larger RBCs toward the pressure node at the channel center, while the substantially smaller bacteria experience weaker acoustic radiation forces and are preferentially transported by the imposed flow and acoustic streaming (Fig. \ref{fig1}b). The separation is further enhanced by adding glycerol to PBS, which modifies the acoustic properties of the medium and reduces the positive acoustic contrast factor of bacteria while retaining sufficient positive contrast for focusing and removal of larger hematocrits. Thus, medium-property tuning increases the differential response of bacteria and RBCs without requiring additional actuation mechanisms. The bacteria-enriched fraction collected from the side outlets is subsequently transferred to a nutrient medium optimized for impedance detection (Fig. \ref{fig1}c). Here, the medium conductivity is tuned to balance the impedance response against the measurable electrical current, providing an optimal regime for resolving changes associated with bacterial growth. The two modules therefore employ independent medium-property control: acoustic impedance tuning promotes selective bacterial separation, whereas electrical conductivity tuning enhances bacterial detection. This sequential strategy combines physical enrichment with growth-dependent electrical readout in a single workflow.

\begin{figure*}[h!]
    \centering
    \includegraphics[width=1\linewidth]{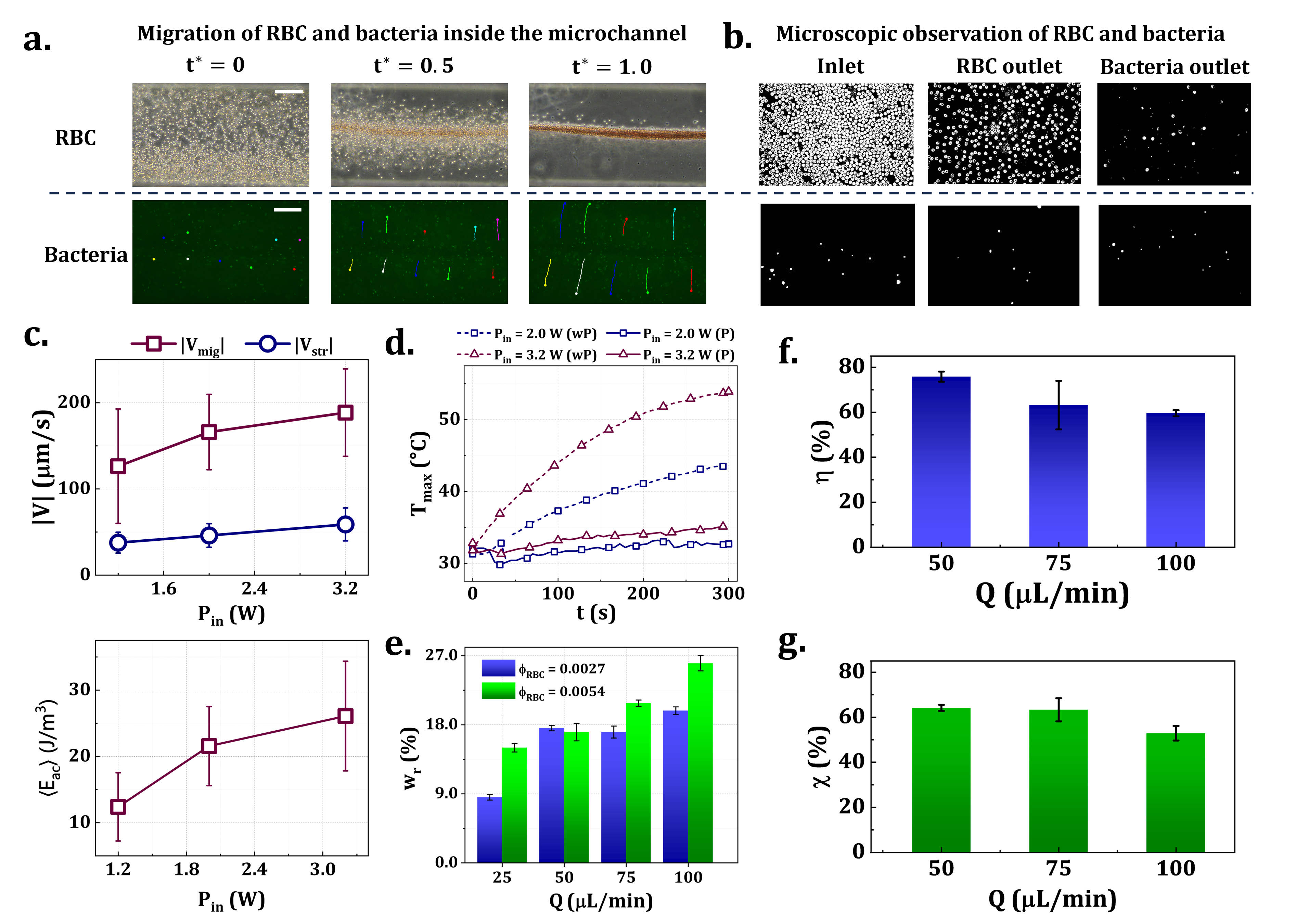}
    \caption{\textbf{Experimental characterization of bacterial separation in PBS medium. }(a) Experimental visualization of RBC migration toward the channel-center pressure nodal plane and bacterial trajectories following vortical acoustic streaming. (b) Representative microscopic images of RBCs and bacteria within the microfluidic channel and at the RBC and bacterial outlets after separation. (c) Acoustic energy density and corresponding RBC acoustic migration velocity and bacterial acoustic-streaming velocity as a function of input acoustic power. (d) Device temperature at two input acoustic powers and temperature control achieved using Peltier cooling. (e) Dimensionless RBC focusing width as a function of flow rate at two RBC volume fractions. Bacterial recovery efficiency (f) and purity (g) at the bacterial outlet as a function of flow rate.
    }
    \label{fig2}
\end{figure*}

\subsection{Experimental observation and characterization of bacterial separation in PBS medium}
The acoustofluidic device comprised a 375 $\mu$m-wide, 100 $\mu$m-deep silicon microchannel fabricated using conventional photolithography techniques and deep reactive ion etching, followed by sealing with a borosilicate glass wafer by anodic bonding. A piezoelectric transducer with a rated central frequency of 2.0 MHz is bonded beneath the device with conductive epoxy. The system is driven by a signal generator and a power amplifier which generates the acoustic standing wave within the fluidic medium. Diluted human blood with dilution level: between $100\times$ and $25\times$, spiked with predetermined concentrations of \textit{E. coli}, was introduced under controlled flow using a high-precision syringe pump, with larger blood components collected from the central outlet and bacteria-enriched fractions from the side outlets; separation was visualized in real time using a high-speed camera-equipped microscope. Details of device fabrication and experimental device operation can be found in \textit{Materials and Methods} section.

\begin{figure*}[h!]
    \centering
    \includegraphics[width=1\linewidth]{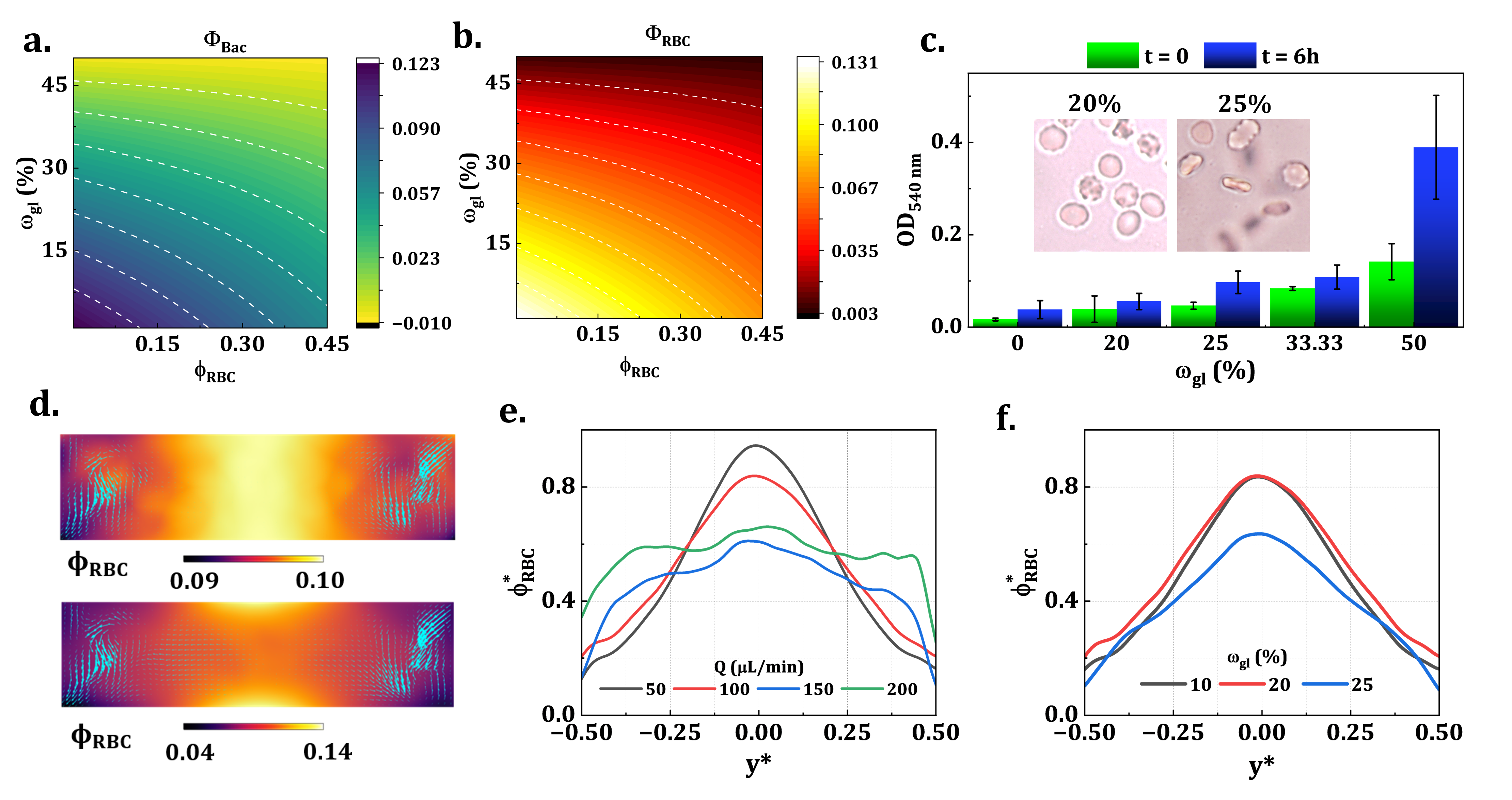}
    \caption{\textbf{Acoustic-property tuning for optimization of bacterial separation. }(a and b) Predicted acoustic contrast factors of bacteria (a) and RBC (b) as functions of glycerol concentration and RBC volume fraction, showing selective reduction of the bacterial acoustic contrast while retaining a positive RBC contrast over the relevant operating range. (c) Optical density of blood suspensions in PBS containing different glycerol concentrations over 6 h; inset shows representative images of RBCs suspended in the corresponding media. (d) Temporal evolution of the RBC volume-fraction distribution across the channel cross-section; cyan arrows indicate the acoustic-streaming velocity, with out-of-plane streaming vortices most pronounced in RBC-depleted regions. Numerically predicted distributions of the nondimensional RBC volume fraction across the transverse plane at different imposed flow rates at constant acoustic power (e) and at increasing glycerol concentrations (f). 
    }
    \label{fig3}
\end{figure*}

We first characterized separation in PBS medium as the baseline condition. Under acoustic excitation, RBCs migrated towards the pressure node at the channel center and formed a focused band, whereas the much smaller bacteria were predominantly transported toward the side outlets by imposed flow and acoustic streaming (Fig. \ref{fig2}a, Supplementary Note 2). The collected fluid volumes from both outlets, outlet $O_1$ for blood cells and $O_2$ for bacterial cells, are visualized under a microscope. Experimentally obtained images are binarized, followed by suitable thresholding, for quantification of collected species at each outlet, which enables determination of recovery efficiency and purity. The processed images are presented in Fig. \ref{fig2}b and Supplementary Fig. S3. 

In order to quantify the acoustic response of the system subjected to ultrasonic exposure, the characteristic velocities of RBCs and bacterial cells are computed from experimentally obtained videos of trajectories of suspended cells (Supplementary Video S1 and S2). The entity under investigation is chosen arbitrarily and the trajectories are evaluated using open-source image processing software, ImageJ. Under stop-flow conditions, bacterial cells initially present away from the acoustically focused RBC band are primarily driven by acoustic streaming-induced drag forces. The evaluation of velocities of individual bacterial cells over a period of time, thus enables estimation of acoustic streaming velocities, as depicted by $|V_{str}|$ in Fig. \ref{fig2}c. Red blood cells, on the other hand, are predominantly driven by acoustic radiation forces and are observed to migrate towards the center of the microchannel. The characteristic velocity of RBCs, as given by $|V_{mig}|$ in Fig. \ref{fig2}c, is evaluated in a manner identical to those of bacterial cells; the tracking however is continued till the point that the arbitrarily chosen red blood cell merges with the acoustically focused band. This further enables us to estimate the acoustic energy density within the fluid medium, under different driving input powers, using a semi-analytical approach by balancing the primary acoustic radiation force against Stokes' drag \cite{barnkob_measuring_2012},

\begin{equation}
\langle E_{ac} \rangle = \biggl( \frac{3\mu}{4k^2 a^2 \Phi_{ac} t}   \biggr) log \biggl[ \frac{tan(ky_0)}{tan(ky_1)}   \biggr]
\end{equation}

where, $y_0$ and $y_1$ denote the initial and final positions of the RBC being tracked, while $t$ denotes the time period taken by the RBC to traverse from initial to final position, while $\Phi_{ac}$ denotes the acoustic contrast factor, $k$ denotes the wavenumber, $a$ denotes the characteristic radius of red blood cell, and $t$ denotes the timescale of migration. The contrasting migration of the larger blood components and those of bacterial cells can be attributed to the competing effects of acoustic radiation forces and acoustic streaming-induced drag forces. The acoustophoretic mobility of a suspended particle can be scaled as, $u_{ac} \sim (a^2 \langle E_{ac} \rangle \Phi_{ac} / \mu_f)$, while the acoustic streaming-induced velocity scales as, $u_{str} \sim \psi \langle E_{ac} \rangle/\rho_f c_f^2$, where, $\psi$ is a geometry-dependent factor based on geometric microchannel dimensions, while, $\rho_f, c_f$ denote the density and speed of sound in the host medium respectively. The ratio of the mobilities induced by these forces can thus be scaled as, $u_{ac}/u_{str} \sim (a^2 \Phi_{ac} \rho_f c_f^2/\psi \mu_f)$. Since the acoustic contrast factors for both RBC and bacterial cells are in the same order-of-magnitude, the resultant mobility ratio thus scales with the square of the characteristic sizes of RBC and bacteria. Transport of larger RBCs are, thus, dominated by acoustic radiation forces migrating them across streamlines, while bacterial cells are transported by hydrodynamic action of acoustic streaming and imposed fluid flow.

Increasing throughput while retaining high bacterial recovery efficiency demands a tradeoff between driving acoustic power input and imposed fluid flow rates for the acoustophoretic separation module. Increasing driving input power, however, resulted in significant temperature rise of the acoustofluidic system as measured using infrared thermal imaging (details in \textit{Materials and Methods}), which could potentially result in loss of cellular viability \cite{lepock_relationship_1989, membrillohernandez_thermallyinduced_1995, tsuchido_destruction_1985}. Acoustothermal temperature rise also favors the nucleation and growth of dissolved microbubbles which disrupt the centerline focusing of RBCs and hence, adversely impact the purity of the isolated fluid samples; this has been demonstrated experimentally in Supplementary Video S3. This mandated the usage of a Peltier cooling element which regulated the temperature of the system within a few degrees of baseline temperature (Fig. \ref{fig2}d, Supplementary Note 1 and Supplementary Fig. S4), thus enabling prolonged period of device operation at higher driving powers and facilitating enhanced throughput of bacterial isolation from blood. 

The acoustophoretic separation performance of the device was then evaluated at increasing fluid flow rates. Increasing imposed fluid flow rates was accompanied by a broadening of the RBC focused band width at constant driving powers (Fig. \ref{fig2}e and Supplementary Fig. S2). This further resulted in reduced recovery efficiency and purity of extracted fluid volumes consistent with the reduced residence time, $t_{res} \sim (L⁄U_f)$, which limits transverse RBC migration, (Fig. \ref{fig2}f and Fig. \ref{fig2}g). Moreover, since bacterial cells retain a relatively high positive acoustic contrast factor in PBS, bacteria initially located near the focused RBC stream can also migrate towards the pressure node, reducing their recovery at the side outlets. Consequently, at high imposed flow rates ($Q_f \approx 100 \mu L/min$), bacterial recovery and purity decreased to $\sim 60\%$ and $\sim 50\%$ in PBS medium respectively.

\subsection{Acoustic impedance tuning for optimization of separation performance}

The baseline experiments revealed that bacterial recovery in PBS is limited by the residual acoustic radiation force acting on bacteria. This motivated us to explore whether tuning the acoustic properties of the suspending medium could selectively suppress bacterial acoustophoretic migration towards the centerline while preserving focusing of larger hematocrits. We used glycerol to modify the acoustic impedance of the PBS-based host fluid medium and developed a coupled analytical-numerical model to determine the resulting effective properties of RBC suspensions and acoustic contrast factors (Supplementary Note 2). Glycerol was selected owing to the fact that low-to-moderate concentrations do not significantly affect bacterial growth rates; this is in contrast to media like dextrose commonly used for impedance tuning in literature \cite{chen_high-throughput_2016} where the medium itself can promote bacterial growth and thus lead to erroneous inferences \cite{elbing_recipes_2019, tao_functional_1999}. 

The acoustic response of the system is modeled by treating the blood suspension as an effective medium; RBC constitute the dense phase whereas bacterial concentrations remain sufficiently dilute to have negligible influence on the bulk properties. For a glycerol-PBS host medium, the density, viscosity, and compressibility are first determined as functions of glycerol fraction, and the effective properties of the RBC suspension are then obtained from the dense-suspension model (Supplementary Note 2 and Supplementary Fig. S5). In particular, the effective wavenumber $k_{eff}$ is obtained from the nonlinear dispersion relation for a viscous RBC suspension, which accounts for the coupling between RBC concentration, viscous dissipation, and the host-medium properties \cite{atkinson_acoustic_1992},

\begin{equation}
    k_{eff}^2 = \biggl( \frac{\omega^2}{\kappa_{mix}}\biggr) \biggl[  \frac{(A + i\omega B )\rho_{mix} + i \omega \rho_{RBC} \rho_l (1-\phi_{RBC})}{A + i\omega B + i\omega \rho^* (1-\phi_{RBC})} \biggr]
\end{equation}

Details of the associated parameters along with the complete analytical model and numerical framework can be found in Supplementary Note 3. The analytical model predicted that increasing glycerol concentration substantially modifies the effective density, compressibility, and sound speed of the suspension (Supplementary Note 2 and Supplementary Fig. S5) and consequently the acoustic contrast factors of both RBCs and bacteria (Fig. \ref{fig3}a, Fig. \ref{fig3}b). Within the relevant haematocrit range, increasing glycerol volume fractions progressively reduced the positive acoustic contrast factor of bacteria while retaining a positive contrast factor for RBCs. Because $F_{ARF} \sim a^3 \Phi_{ac,eff}$, the reduction in $\Phi_{ac,eff}$ of bacterial cells strongly suppresses residual bacterial acoustophoretic migration, thus allowing hydrodynamic drag and acoustic streaming to dominate the transport, while the larger RBCs retain the tendency for acoustophoretic migration and focusing towards the pressure node. The analytical framework also permits a theoretical scaling of the band width, for a given volume fraction of acoustically focused RBCs (details in Supplementary Note 3),

\begin{equation}
    w_b \sim \biggl( \frac{Q\mu_{eff}}{\omega \langle E_{ac} \rangle \Phi_{ac,RBC} } \biggr) g(d_{RBC},\phi,\phi_m,c_{eff},w,h)
\end{equation}

The corresponding theoretical scaling enables us to deduce the effects of these interconnected parameters. Increasing the imposed flow rates ($Q$) reduces the timescale of residence, thus hindering acoustophoretic migration and focusing. Similarly, large increase in effective fluid viscosity ($\mu_{eff}$) or significant decrease/inversion of acoustic contrast factor of RBCs ($\Phi_{ac,RBC}$) due to addition of large volume fractions of glycerol, results in dampening of acoustic wave amplitude, reduces magnitude of acoustic radiation forces and increases timescale of acoustophoretic migration, thus hindering focusing and leading to expansion of the focused band. In contrast, increasing acoustic energy density ($\langle E_{ac} \rangle$) can enhance focusing, but is associated with higher acoustothermal effects as delineated in preceding sections. An increase in actuation frequency ($\omega$) is predicted to result in a decreased band width; for half-wave standing-wave based BAW-systems however, an increased frequency correlates with a reduced characteristic channel dimension which would result in increased hydrodynamic resistance to suspension flow and can lead to clogging, adherence of cellular debris and other unwanted effects during device operation with higher volume fractions of haematocrits.

Thus, medium-property tuning selectively rebalances the competing forces acting on bacteria and RBCs. The tuning window is bounded at both ends. At lower glycerol concentrations, the bacterial contrast factor remains sufficiently positive such that residual acoustophoretic migration is not suppressed. At high glycerol concentrations, the acoustic contrast of RBCs can also approach zero or invert in sign thus leading to wall-directed migration, while increased effective medium viscosity enhances acoustic damping and reduces the acoustic energy density within the fluid volume. Theoretical calculations revealed that, for the diluted blood used here ($\phi_{RBC} \approx 10 - 20\%$), glycerol concentrations of approximately $15-40\%$ progressively reduce bacterial acoustic contrast factor while retaining positive RBC contrast factor; at still higher concentrations, acoustic contrast factors for both species can reverse.

Experimental realizations of impedance tuning, however, presents a contrasting scenario. In order to evaluate the effects of changing medium properties on haematocrits, different fluid media were prepared with increasing percentages of glycerol addition. Blood samples were procured from healthy donors, and were added into the prepared fluid media at average percentages resembling experimental conditions. The structural integrity of red blood cells was evaluated through bright-field imaging over prolonged durations of time (see inset of Fig. \ref{fig3}c and Supplementary Fig. S7). It can be observed that at lower volume fractions of glycerol ($\omega_{gl} \approx 20\%$), the structural integrity of red blood cells is retained. In contrast, at relatively higher volume fractions ($\omega_{gl} \approx 25\%$), the red blood cells begin to get deformed over relatively shorter durations. In order to quantitatively evaluate the effect of increasing glycerol volume fraction on the integrity of red blood cells, additional experiments are performed with hemoglobin release assay (details in \textit{Materials and Methods}). Increasing optical density values, corresponding to a wavelength of 540 nm, depicts the disintegration of membrane of red blood cells and subsequent leakage of intracellular hemoglobin into the medium. The results of hemoglobin release assay for increasing percentages of glycerol are presented in Fig. \ref{fig3}c. The results clearly illustrate that increasing glycerol volume fraction is associated with elevated optical density values at 540 nm, thus, providing an experimental upper limit to the volume fraction of glycerol that can be employed for acoustic impedance tuning of medium properties. Together, the analytical predictions and biological constraints identified $20\%$ glycerol in PBS as the optimum operating condition for subsequent separation experiments.

\begin{figure*}[h!]
    \centering
    \includegraphics[width=0.95\linewidth]{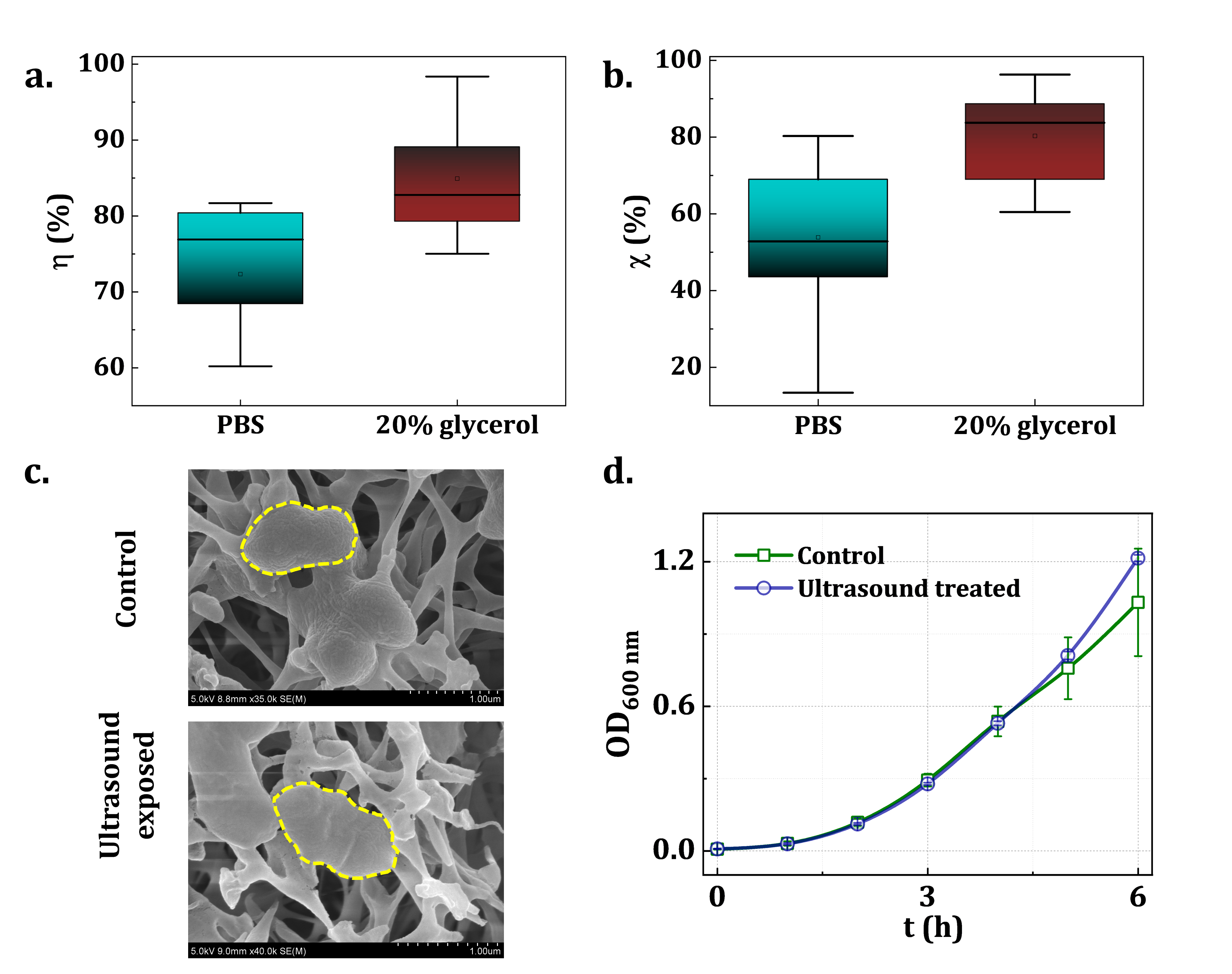}
    \caption{\textbf{Bacterial isolation in an acoustic-property-tuned medium.} (a) Comparison of bacterial recovery efficiency and purity in PBS and PBS containing $20\%$ glycerol under the selected separation conditions. (b) Representative scanning electron microscopy (SEM) images of bacteria subjected to the combined acoustic and hydrodynamic fields during separation, compared with untreated control cells. (c) Growth profiles over 6 h of bacteria collected after acoustofluidic separation compared with untreated control cells.
    }
    \label{fig4}
\end{figure*}

\begin{figure*}[h!]
    \centering
    \includegraphics[width=1\linewidth]{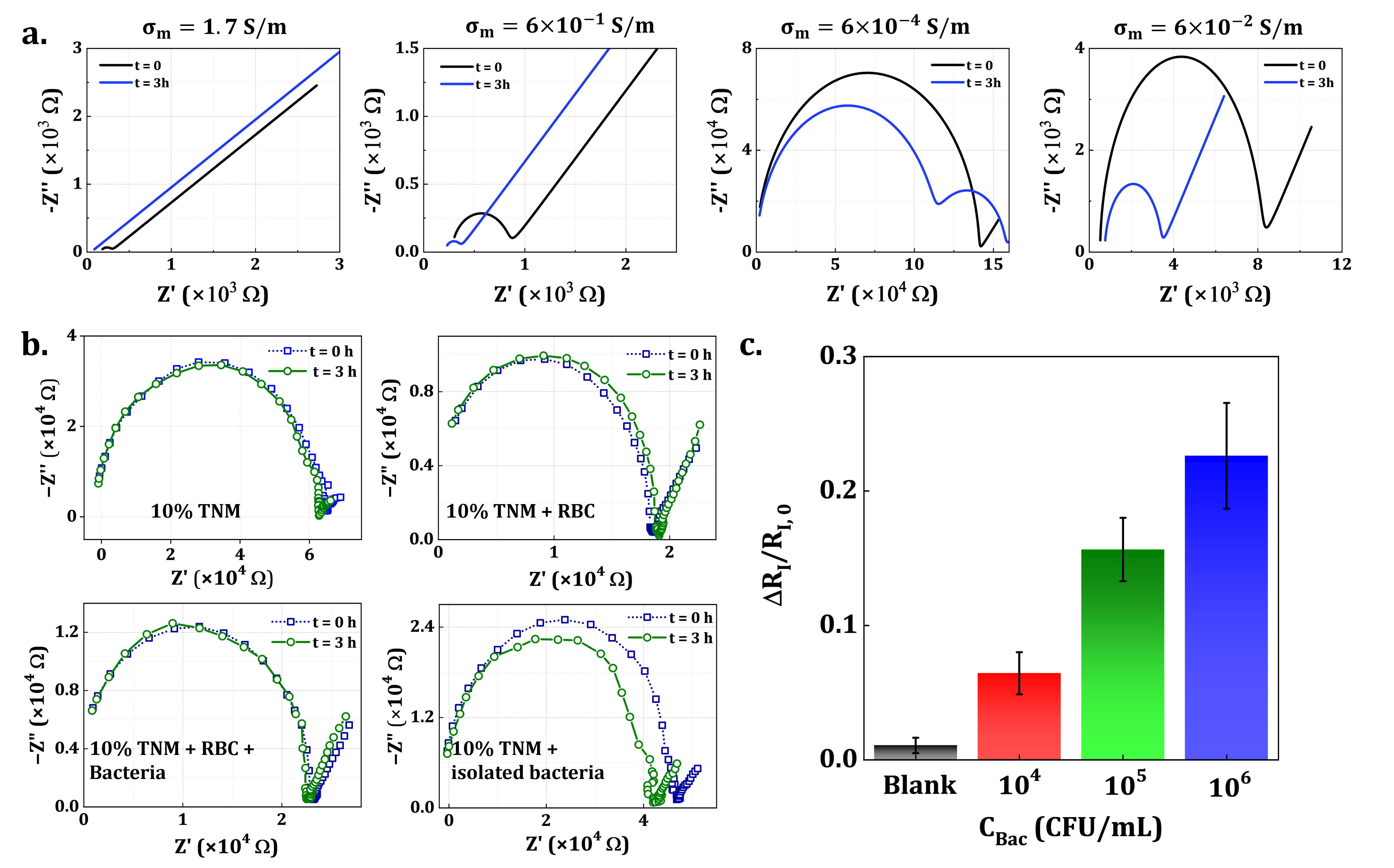}
    \caption{\textbf{Electrochemical impedance-based detection of bacteria in acoustically isolated samples.} (a) Theoretically predicted variation of the overall system impedance with medium conductivity, identifying an intermediate-conductivity regime around $10^{-2}$ S/m favorable for impedance measurement. (b) Experimentally measured Nyquist plots for different sample conditions: (i) blank $10\%$ TNM medium, (ii) RBCs in $10\%$ TNM medium, (iii) RBCs and bacteria in $10\%$ TNM medium, and (iv) the acoustically isolated bacterial fraction in $10\%$ TNM medium. (c) Normalized impedance signal (NIS) measured from acoustically isolated samples obtained from blood spiked with different initial bacterial concentrations, showing a concentration-dependent response down to $10^4$ CFU/mL, compared with the corresponding control sample.
    }
    \label{fig5}
\end{figure*}

Next, we resolved the suspension transport using three-dimensional numerical simulations that simultaneously solve the material property-dependent hydrodynamic field and the spatial evolution of the RBC volume fraction, by incorporating acoustic body forces, particle-flux induced migration forces, and hydrodynamic forces arising out of reactions from the dense suspension phase onto the fluid medium as volumetric source terms. The simulations reproduced the progressive migration of RBCs from the channel periphery toward the centreline pressure node, where they formed a focused band, while transverse acoustic streaming transported smaller bacterial cells away from the focused RBC stream (Fig. \ref{fig3}d). The simulations further revealed a throughput–focusing trade-off. Increasing the imposed flow decreases the RBC residence time and therefore the time available for cross-stream acoustophoretic migration, resulting in a broader focused band (Fig. \ref{fig3}e). RBCs remained well focused up to approximately 100 $\mu L/min$, whereas higher flow rates disrupted focusing because reduced residence time limited transverse acoustophoretic migration as evident in the distorted volume fraction distribution of RBCs across the channel width in Fig. \ref{fig3}e; this established 100 $\mu L/min$ as a favorable operating condition balancing high recovery efficiency and throughput. Glycerol tuning produced a similar effect by reducing the RBC acoustic radiation force through the glycerol volume fraction-dependent acoustic properties of the suspension; consequently, increasing glycerol broadened the RBC distribution and reduced the peak central concentration (Fig. \ref{fig3}f). At $20\%$ glycerol, substantial central focusing was retained, whereas further increases progressively weakened focusing. In contrast, the spatial distribution of the transverse acoustic streaming velocity field was only weakly affected by glycerol concentration (Supplementary Note 3 and Supplementary Fig. S6), with modest reduction in streaming velocity magnitudes attributed primarily to increased viscous damping. Thus, glycerol primarily rebalances acoustophoretic migration relative to streaming and flow, providing the physical basis for enhanced bacterial recovery while retaining sufficient RBC focusing.

\subsection{Isolation of bacterial cells in acoustically tuned medium}
Having identified a volume fraction of $20\%$ glycerol in PBS as a favorable medium for acoustic impedance tuning, we evaluated bacterial separation under the selected operating conditions. The acoustofluidic device was operated at 100 $\mu$L/min and an acoustic input power of 3.2 W, with active Peltier cooling to maintain stable operation. The results of acoustophoretic separation of bacterial cells from blood in acoustically tuned medium are presented in Fig. \ref{fig4}a and Fig. \ref{fig4}b. Compared with PBS, the glycerol-tuned medium exhibits substantially improved system performance, increasing bacterial recovery from $\sim 60\%$ to $\sim 90\%$ and purity at the bacterial outlet from $\sim 50\%$ to $\sim 80\%$ (Fig. 4a,b). The simultaneous increase in recovery and purity is notable because flow-based separation typically involves a recovery–purity trade-off: increasing imposed fluid flow rates toward the bacterial outlets enhances bacterial collection and throughput, but also increases hydrodynamic entrainment of RBCs, reducing purity. This trade-off is evident in PBS, where recovery reaches $\sim 60\%$ while purity remains $\sim 50\%$, corresponding to flow rate of $Q_f \approx 100 \mu$L/min. Acoustic-property tuning instead alters the underlying force balance. Glycerol reduces the positive acoustic contrast factor of bacteria and hence lowers the residual acoustic radiation forces acting on bacterial cells, thereby reducing their cross-stream acoustophoretic migration toward the RBC-focused stream and favoring transport by the imposed flow and acoustic streaming toward the bacterial outlets. In contrast, the larger RBC retain sufficient acoustic response under the selected glycerol concentration and acoustic power to remain focused toward the channel-center pressure node. Thus, the same medium modification that promotes bacterial recovery preserves the separation of RBC from the bacterial outlet. The increased viscosity of the glycerol-containing medium further suppresses unwanted cross-stream displacement of focused RBCs. Optimized selection of glycerol-tuning for acoustic impedance alteration without any significant increase in effective fluid viscosity, accompanied by proper control of imposed flow rates thus allows increased bacterial recovery without the corresponding increase in RBC carryover that limits purity in PBS. This establishes that acoustic medium-property control can mitigate the conventional recovery–purity trade-off by selectively rebalancing bacterial transport, RBC focusing, and hydrodynamic flow. 

Subsequent detection of isolated bacterial cells in fluid volumes relies on retention of long-term viability of bacteria and invariance of proliferation rates. This motivated us to evaluate the influence of synergistic ultrasonic and hydrodynamic stresses on the acoustically treated bacterial cells. Additional experiments were performed with collection of fluids from side outlets into a tube pre-filled with glutaraldehyde solution ($2.5 \%$ v/v) in order to arrest the morphological alterations of bacterial cells, if any. Scanning electron microscopy (SEM) was performed on the \textit{fixed} bacterial cells (details in \textit{Materials and Methods}) which established no appreciable morphological disruption after acoustic treatment compared with untreated controls (Fig. \ref{fig4}c and Supplementary Fig. S8). In addition, isolated bacterial cells were seeded onto a substrate for growth in order to evaluate the long-term proliferation of acoustically treated bacteria (details in \textit{Materials and Methods}). The experimentally obtained growth curves for the acoustically-treated group against the control group did not exhibit any significant differences over a period of 6 h (Fig. \ref{fig4}d). Thus, the acoustic and hydrodynamic stresses under the selected operating conditions do not measurably impair bacterial proliferation, yielding a bacteria-enriched fraction suitable for subsequent growth-dependent detection. 

\subsection{Electrochemical impedance-based detection of isolated bacterial cells}
The acoustofluidic separation workflow is subsequently coupled to an electrochemical impedance-based detection module, wherein, recovered bacterial fractions were transferred to a poly-L-lysine-functionalized EIS device containing nutrient medium, and impedance spectra were acquired before and after incubation (see \textit{Materials and Methods} for details). The physical basis of electrochemical impedance response involves both the bulk electrical properties of the bacterial suspension and the electrode-electrolyte interface; downstream detection thus requires a medium that supports both bacterial growth and a measurable electrical response. The presence of bacterial cells modifies the effective complex permittivity of the suspension owing to the differences in dielectric properties of bacterial cells with respect to the host fluid, which can be described using a Maxwell effective-medium model (Supplementary Note 5). In addition, bacterial growth increases the concentration of metabolites and ionic species in the medium which changes the ionic strength, and hence, the electrical double layer at the electrode-electrolyte interface. In particular, the electrical double layer thickness and the capacitance at the electrode-electrolyte interface are given by,

$$
\lambda_D = \sqrt{\frac{\epsilon_{mix} \epsilon_0 R T}{2 F^2 [I]}}
$$

$$
C_{dl} = \frac{\epsilon_{mix} \epsilon_0 A_{elec}}{\lambda_D}
$$

where, $\epsilon_{mix}$ denotes the complex relative permittivity of the suspension of bacterial cells, $\epsilon_0$ denotes the permittivity of free space, $R$, $F$ denote the universal gas constant and Faraday constant respectively, while, $[I]$,$A_{elec}$,$\lambda_D$ refer to the ionic concentration, area of the electrodes and electrical double layer thickness respectively. Bacterial metabolism, thus, increases ionic strength, decreases the Debye length, and consequently alters the double-layer capacitance and hence, the interfacial impedance. 
The overall impedance response can therefore be represented by the series contribution of the bulk suspension and the electrode double layer, $Z_{sys}=Z_{bulk}+2Z_{int}$, with the bulk contribution to the system impedance governed by the complex permittivity, $\epsilon_{mix}^* = \epsilon_{mix} - (j \kappa_{mix}/(\omega_e \epsilon_0))$, wherein, $\kappa_{mix}$ refers to the conductivity of the suspension and $\omega_e$ denotes the frequency of electrical signal used in electrochemical impedance measurements. While the impedance response of the system changes primarily due to impedance changes at the electrode-electrolyte interface, the conductivity of the bulk medium is still an important design parameter. At high conductivity, the bulk impedance scales approximately as $|Z_{bulk}| \sim (1⁄\kappa_{bulk})$, and hence,  $\Delta |Z_{bulk}|\propto (1⁄(\kappa_{bulk}^2))$, so although a highly conductive medium can support bacterial growth, it produces a low baseline impedance and strongly attenuates the impedance change generated during growth. Conversely, very low conductivity produces a large impedance and therefore a small measurement current, $|I_{AC}| = V_{AC}⁄(|Z_{sys}|)$, which reduces the signal-to-noise ratio owing to the comparable magnitudes of the resulting system currents to leakage and electromagnetic interference components. This implies that the detection medium must balance two competing requirements: sufficient ionic conductivity for sustained bacterial proliferation, but sufficiently low conductivity to retain a measurable impedance and growth-induced signal.  By varying the medium conductivity from $10^{-4}$ S/m to $1.0$ S/m, the theoretical model (Supplementary Note 5) enabled identification of an intermediate-conductivity regime with improved signal (Fig. \ref{fig5}a). Tryptone nutrient medium (TNM) in the concentration range of $10\%$, with a conductivity of $\sim 10^{-2}$ S/m, lies within this regime and hence, was selected as the experimental detection medium of choice.  

The bacterial suspensions were introduced into the microfluidic detection module that is pre-functionalized with poly-L-lysine to facilitate bacterial adhesion. This is followed by a washing step, wherein, the glycerol-tuned PBS medium is replaced by $10\%$ TNM medium; this ensures an optimal bacterial growth medium while ensuring establishment of appreciable baseline impedance values by removal of glycerol-tuned PBS medium with high medium ionic concentrations. We first examined the importance of isolating bacterial cells from large populations of hematocrits by comparing blood-containing bacterial samples with the acoustically isolated bacterial fraction. The $10\%$ TNM control and whole-blood samples, with or without bacteria, exhibited little discernible impedance change over 3 h, whereas the bacteria-enriched fraction showed a clear shift in the Nyquist response (Fig. \ref{fig5}b), demonstrating the importance of bacterial isolation for resolving the growth-induced electrical signal. The dominant RBC population masks the relatively small impedance changes associated with bacterial growth, while RBC lysis can further increase medium conductivity and promote electrode fouling. Thus, isolation of bacteria from hematocrits is quintessential for resolving the changes in impedance signal induced due to growth-dependent dielectric response of fluid samples containing bacterial cells.

Next, the influence of bacterial concentration on the electrical impedance response of the system was evaluated using the complete isolation-detection workflow. Blood samples spiked with different initial concentrations of bacterial cells : $10^6$, $10^5$ and $10^4$ CFU/mL were processed through the acoustofluidic isolation module, followed by electrochemical impedance detection. The normalized impedance signal, defined as, $NIS=-(\Delta R_{int})⁄R_{int,0}$ , where $R_{int,0}$ denotes the real part of baseline impedance value at $t=0$ and $\Delta R_{int}$ denotes the change in real part of impedance response of the microfluidic system following the period of investigation, was determined from the low-frequency interfacial impedance shift after 3 h of incubation as represented in Fig. \ref{fig5}c. NIS increased systematically with bacterial concentration, reaching $\sim 20\%$ at $10^6$ CFU/mL, while diminishing to $\sim 5\%$ at $10^4$ CFU/mL (Fig. \ref{fig5}c), consistent with the larger number of adhered cells and greater production of ionic metabolites at higher bacterial concentrations. A nonlinear fitting procedure associated with a calibration model (see \textit{Materials and Methods} and Supplementary Fig. S9 for details) predicts a $5\%$ level of detection (LOD) of approximately $9.8 \times 10^3$ CFU/mL, which is found to be in close agreement with the experimentally observed response near $10^4$ CFU/mL. The proposed mechanism in this study, thus establishes a synergistic framework wherein acoustic impedance-tuning promotes isolation of bacteria from blood samples, while optimization of medium electrical conductivity facilitates a balance between baseline impedance values and bacterial proliferation conditions, enabling direct quantification of isolated bacterial concentrations through a measurable variation of impedance signal.

\section{Discussion}
This study essentially establishes that engineering the medium properties provides a common physical strategy for both bacterial separation and electrochemical impedance-based detection. During acoustophoretic recovery, glycerol-mediated tuning of the suspending medium alters the effective acoustic properties of the blood suspension and, consequently, the acoustic contrast factors of bacteria and RBCs. The analytical model predicts this selective force rebalancing and guides the operating window, while high-fidelity three-dimensional numerical simulations capture the resulting competition among acoustic body forces, particle-flux induced migration forces and reaction forces exerted by the dense suspension phase onto the fluid. Experimentally, this medium tuning enhances bacterial recovery from approximately $75\%$ to $90\%$ and purity from approximately $50\%$ to $80\%$. For electrochemical detection, the analytical model establishes a complementary role of medium properties: medium conductivity controls the conversion of bacterial growth into a measurable impedance response. The model links bacterial growth and metabolite production to changes in ionic strength, double-layer properties, and interfacial impedance, and predicts an intermediate-conductivity regime in which bacterial growth remains supported while impedance sensitivity is retained. The optimized $10\%$ TNM provides this balance. Experimental measurements of acoustically recovered samples against control experiments highlight the need for removal of the dominant RBC background in order to resolve the electrical impedance signal due to bacterial proliferation. Acoustic treatment preserves bacterial morphology and proliferation rates, thus enabling growth-dependent detection down to approximately $9.8 \times 10^3$ CFU/mL. Together, these results establish medium-property engineering as a design principle in which acoustic properties regulate selective physical separation through acoustic contrast factor control, while medium electrical conductivity regulates bacterial signal transduction. The two independently optimized mechanisms thus provide a practical route towards viable bacterial enrichment and label-free impedance detection from blood.

\section{Materials and Methods}

\subsection{Device fabrication}

The acoustofluidic device is fabricated on a 300 $\mu$m thick silicon wafer using conventional photolithography techniques. The silicon wafer was cleaned using piranha and HF cleaning procedures, followed by deposition of a 0.8 $\mu$m thick oxide layer deposition. Photoresist is spin-coated onto the surface of the oxidized wafer followed by UV exposure. Following development of photoresist, the wafer is subjected to buffered HF treatment to dissolve the oxide layer in the exposed region. Deep reactive ion etching (DRIE) was performed to obtain the channel features on the wafer with a depth of 100 $\mu$m; the ultrasonic resonant section in the microchannel has a width of 375 $\mu$m. In order to seal the microfluidic pathways fabricated on the wafer, borosilicate glass wafer is anodically bonded on top of the silicon wafer. Fluidic inlets and outlets are drilled through the top surface of the bonded glass using an in-house computer-controlled micromachining facility. In order to support the tubings, PDMS blocks were bonded onto the surface of the borosilicate glass using an oxygen-plasma cleaner. A commercially procured piezoelectric transducer (Sparkler Ceramics, India) of thickness 1 mm, with its primary mode of vibration along the thickness, is pasted underneath the device using conductive thermosetting epoxy.

\subsection{Device operation}

Experiments are performed by mounting the fabricated device onto a reflected-type microscope (Zeiss AxioVert A1, Germany). Acoustophoretic migration of red blood cells is recorded using high-speed imaging camera(Photron, UK) connected to a PC through software interface (Photron FastCAM Viewer 4). Tubings are connected to two independent modules of high-precision syringe pumps ((neMESYS pump, Cetoni, Germany) for controlling flow rates during the experiment. The system is driven by a signal generator (Rohde \& Schwarz, Germany) whose output signal is amplified by a RF power amplifier (Rohde \& Schwarz, Germany). The amplified signal is monitored using an oscilloscope (Keysight, USA). In order to ensure prolonged durations of operation without introducing frequency shifts due to heating effects, the device and actuating transducer is mounted on a commercially procured Peltier cooling element and the resulting temperature on the transducer surface is monitored using a digital thermocouple. In addition, separate set of experiments are performed for evaluation of temperature rise during ultrasonic actuation, wherein the temperature of the system is monitored using an infrared camera (A6701, FLIR). Prior to starting of experiments, in order to eliminate the presence of microbubbles, the device is primed by flowing a similar fluid under investigation without introduction of a blood suspension. During experiments, the ultrasonically focused stream consisting of larger blood components is extracted from the central outlet, while the separated bacteria is extracted from the side outlets. Variations of flow rates and acoustic input powers will be discussed in the subsequent sections.

\subsection{Bacterial sample preparation}

Experiments were performed using common sepsis causing Escherichia coli - K12 bacteria (modified with plasmid for GFP expression) and wild type E. coli -K12. The bacterial culture was grown overnight in an autoclaved tryptone nutrient medium containing pancreatic digest of casein (10 g/l) and sodium chloride (5 g/l) (1.5$\%$ w/v, from Himedia Labs, India) at $37^o$ C at 240 rpm. Overnight grown culture was centrifuged and resuspended in $1\times$ phosphate buffer saline (PBS) and optical density was adjusted to 0.1 measured at 600 nm using UV-spectrophotometer. 

\subsection{Blood sample preparation with spiked bacteria}

Fresh blood was collected from healthy donors from the Institute Hospital at Indian Institute of Technology Madras (IITM), Chennai, India in Vacutainer tubes coated with ethylenediamine tetra acetic acid sodium salt (Na-EDTA) as anticoagulant and stored at $4^o$C. Whole blood-based experiments were performed on the same day of blood collection. The study was approved by the institutional ethical committee of IITM (IEC/2024-01/ RK/16) and informed consent was obtained from all donors. Blood was diluted (1:100, 1:50 and 1:25 v/v) in PBS or 20$\%$ glycerol (in PBS) based on the experiments. Bacteria were spiked in diluted blood to make $10^6$, $10^5$ ,$10^4$ CFU/mL concentration from E. coli suspension with an optical density value of 0.1.

\subsection{Recovery efficiency and purity calculation}

All samples and separated bacteria were collected after experiments and counted using a hemocytometer in epifluorescence microscopy $50\times$ objective lens (Nikon Ni-E Upright microscope). Bigger cells (RBCs and WBCs) were imaged in bright fields and GFP bacteria were imaged in GFP filters. Image was taken at multiple places on hemocytometer and cells were calculated using ImageJ software. Image was binarized and inverted, and after thresholding, cells were calculated in ImageJ. The number of cells (per $mm^3$) were calculated using the average number of cells in each image and area of captured images with the height of cover slip placed. 

Separation efficiency and purity was calculated using formula mentioned below:

\begin{equation}
\eta_{recovery} = \frac{N_{bac,O_2}}{N_{bac,I}} \times 100
\end{equation}

\begin{equation}
\chi_{purity} = \frac{N_{bac,O_2}}{N_{bac,O_2} + N_{RBC,O_2}} 
\end{equation}

where, the symbols $I$, $O_1$ and $O_2$ refer to the inlet sample, RBC outlet and bacterial outlet, respectively, while $N_{r,p}$ denotes the number of cells of the r-th species collected at the p-outlet.

\subsection{EIS measurement}

Separated bacteria were detected using a developed electrochemical impedance spectroscopy-based microfluidic device $\epsilon-\mu D$ \cite{gopalakrishnan_rapid_2025}.  To prepare the $\epsilon-\mu D$, mold design was printed using a 3D printer and PDMS based channels were prepared with mixed silicon elastomer and curing agent (10:1 ratio w/w) deposited on the mold and incubated $55^o$C  for 12 h.  The channel dimension was ascribed to 1.5 mm (W) $\times$ 14 mm (L) $\times$ 0.5 mm (D). Electrodes were screen-printed on glass slides using carbon graphene paste and heated at $60^o$C for 10 min in the muffle furnace. Two pairs of electrodes (working electrodes - WE, counter electrodes - CE) were printed with working dimensions of 25 mm (L) $\times$ 0.5 mm (W) and 1 mm spacing between two electrodes. The PDMS device was attached on top of electrodes printed glass slide using oxy-plasma bonding. 

The bonded channels were functionalized with poly-L-Lysine (PLL) to create positive charge and incubated for 2 h. Excess PLL was washed with an optimised 10$\%$ Tryptone Nutrient medium (TNM) (100$\%$ TNM was diluted 10 times in miliQ water). 10$\%$ TNM was used to increase the baseline signals to enhance the sensitivity of detection. This device was used for detection of bacteria (with and without separation). Bacterial sample was passed into the functionalized channel, followed by incubation for 30 min. This was then followed by a washing step with the same medium to wash off the sample matrix along with unadhered bacterial cells, and to facilitate bacterial proliferation.

The impedance spectrum was measured with Metroohm DropSens potentiostat between WE and CE with a sinusoidal frequency sweep from 1 MHz to 50 Hz at 50 mV alternative current voltage. Impedance was measured at t = 0 and t = 3 h of incubation time. Spectrum was fitted into the equivalent circuit model using DropView 8400 software to get individual impedance components of the plot. The dominant interfacial impedance value was measured at t = 0 and t =  3 h and the impedance values were normalised using the equation below:

\begin{equation}
NIS = \frac{R_{int,t} - R_{int,0}}{R_{int,0}}
\end{equation}


\subsection{Hemoglobin release assay measurements}

Hemolysis of red blood cells (RBCs) in presence of glycerol was evaluated using spectrophotometer. Different concentration of glycerol solutions were prepared ($20\%$, $25\%$, $33.33\%$ and $50\%$ (v/v) of glycerol in PBS) and blood sample (1:100 dilution ratio) was added in all samples. Prepared samples were incubated at room temperature for 6 h. 3 ml of prepared sample was collected and centrifuged at periodic intervals, every 0th , 2nd ,4th
and 6th h of incubation. The resulting supernatant, containing hemoglobin released due to RBC lysis, was collected and its absorbance was measured at 540 nm wavelength using UV-Visible Spectrophotometer.

\subsection{Scanning electron microscopy of bacterial cells}

In order to perform SEM imaging of acoustically treated bacterial cells, the bacterial cells from the side outlet were collected and fixed in $2.5\%$ glutaraldehyde solution for 2 h to arrest any morphological changes. Following this procedure, fixed bacterial solution was passed through cellulose nitrate filter paper with a characteristic pore size of $0.2 \mu m$ which led to bacterial cells getting entrapped in the filter membrane. The captured bacterial cells were washed and serially dehydrated with increasing concentration of ethanol ($50\%$ and $75\%$ ethanol for 2 and 1 min respectively), following the protocol as delineated in \cite{ghosh_hydrodynamic_2025}. The dehydrated filter paper containing fixed bacterial cells was removed from filter unit and dried overnight. The fixed filter paper was sputter coated with gold for 120 s and SEM image was performed with Hitachi S4800 Field Emission Scanning Electron Microscope (FE-SEM).

\subsection{Nonlinear fitting for variation of NIS with bacterial concentration}

In order to obtain an analytical relationship between the impedance response change of the microfluidic module with the initial spiking concentration of bacterial cells, a two-step procedure is followed. First, different initial concentrations of bacterial suspensions were introduced into the microfluidic module, followed by adherence and incubation, as detailed in preceding section. The microfluidic channel is imaged under fluorescence imaging filter and the number of bacterial cells adhered on unit area of electrodes (per $mm^2$) is quantified using \textit{ImageJ}. Experimental micrographs of adhered bacterial cells, subject to different initial concentrations, have been presented in Supplementary Fig. S9. A linear fitting curve ($R^2 \approx 0.99$) approximates the number of adhered bacterial cells per unit area to the initial cell concentration, as given by,

$$
N_a = [[1.61\times 10^{-3} C + 807.21165]]
$$

where, $N_a$ denotes the number of adhered bacteria (per $mm^2$), $C$ denotes the initial concentration of bacterial cells in CFU/mL, and, $[[.]]$ denotes the floor function (since the number of cells is constrained to be a positive integral value). Next, the normalized impedance signal (NIS) of the microfluidic system with different number density of bacterial cells adhered on the electrodes is measured using the potentiostat setup as detailed in earlier section. This enables us to establish a nonlinear fitting relationship between the NIS and initial bacterial concentration, given as,

$$
NIS = \frac{0.67207 C}{1 + 2.9663\times10^{-5}C}
$$

Extrapolation of this nonlinear fitting curve enables us to determine the level of detection of the electrochemical impedance module down to $5\%$ and $1\%$ levels, which predict minimal conc. levels at $\approx 9.8\times10^3$ CFU/mL and $\approx 2\times 10^3$ CFU/mL, respectively.

\section*{Acknowledgements}
A.K.S. and R.K. acknowledge funding support from Anusandhan National Research Foundation (ANRF), Government of India, through Grant No. ANRF/ARG/2025/000464/ENS, and Ministry of Education, Government of India, under IoE Phase II project. This work was also supported by DBT/Welcome Trust India Alliance Fellowship grant number IA/E/20/1/505645 awarded to Dr. Richa Karmakar. The authors acknowledge support of CNNP, IIT Madras for the device fabrication. The authors thank Prof. Pushpavanam Subramaniam (IIT Madras) for access to his potentiostat for electrochemical impedance measurements.

\section*{Author contributions}
D.M. performed experiments, carried out data analysis, prepared schematics and figures and wrote the paper. S.N. devised the core idea of the research, performed experiments and numerical simulations, carried out data analysis, and wrote the paper. A.K.S. devised the core idea and supervised the research, gave key suggestions to improve the research, and wrote the paper. R.K. supervised the research and gave key suggestions to improve the research.  

\section*{Competing Interests}
The authors declare no competing interests.
\\

\hrule
\newpage

\section*{Supplementary Information for\\
    \textbf{ "Tunable control of medium properties enhances isolation and detection of bacteria from blood"\\
    }
}
\begin{center}
    Diksha Mall \textsuperscript{a,1}, Subhas Nandy \textsuperscript{a,2}, Richa Karmakar \textsuperscript{*,1}, Ashis K Sen \textsuperscript{*,2} 
\end{center}
\hrule

\setcounter{equation}{0}
\setcounter{section}{0}
\setcounter{figure}{0}
\renewcommand{\figurename}{Fig.S}

\begin{figure*}[h!]
    \centering
    \includegraphics[width=1\linewidth]{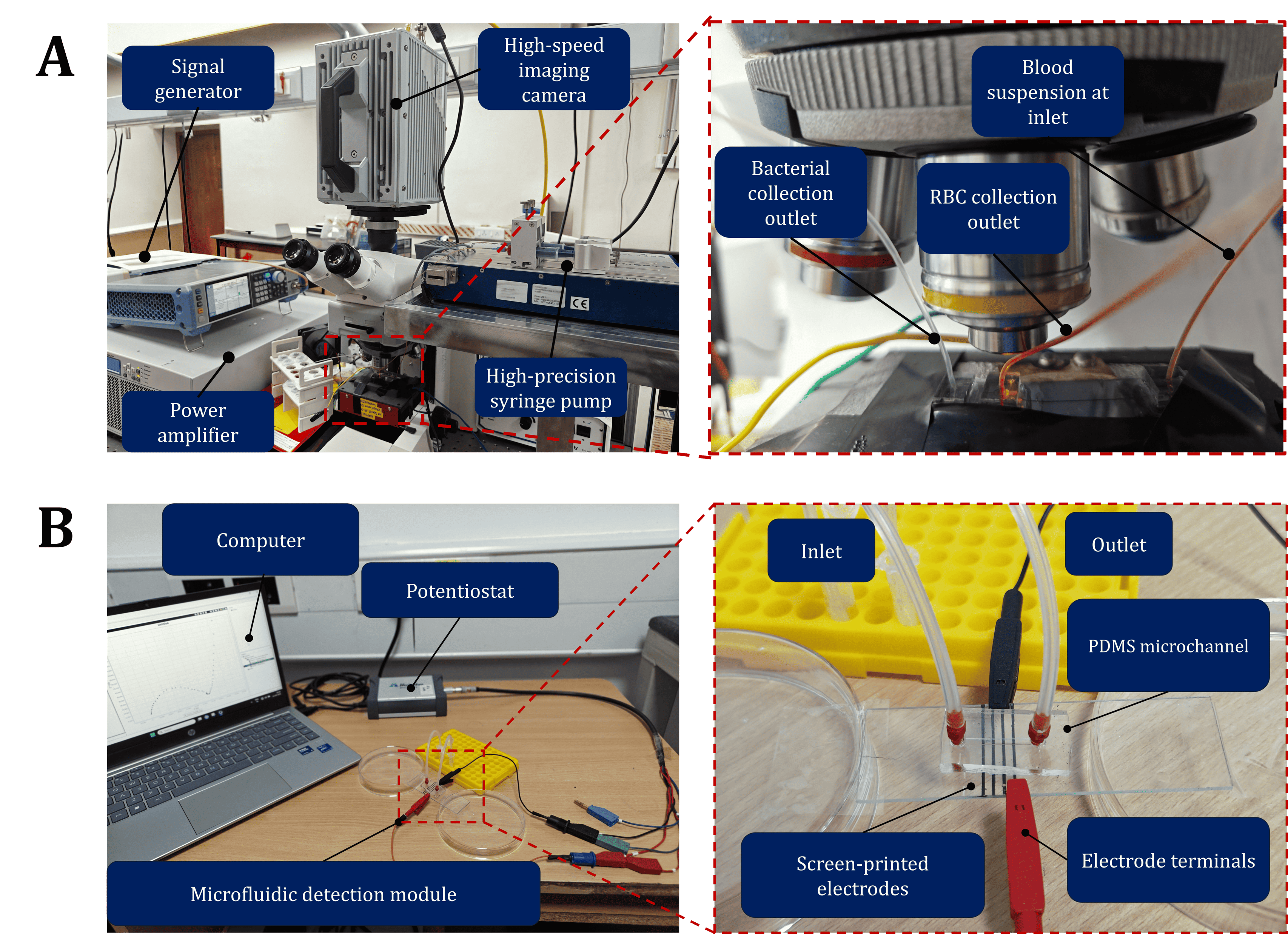}
    \caption{\textbf{Experimental setup of the acoustofluidic separation and electrochemical impedance-based detection modules for bacterial isolation and detection from blood.} A) Real-time images of the experimental setup demonstrating the acoustofluidic device, driven by means of a signal generator and a power amplifier. Fluid flow is regulated using a high-precision syringe pump. Experiments are visualized under a microscope under $10 \times$ magnification, equipped with monochromatic high-speed imaging camera. Fluidic samples are collected from different conduits into separate Eppendorf tubes for further quantification and processing. B) Real-time image of the experimental setup underlying the electrochemical impedance-based detection module. The system consists of a microfluidic channel bonded onto a glass slide with screen-printed electrodes; fluidic passages permit introduction of isolated bacterial samples into the microfluidic channel. The electrode terminals are connected to a potentiostat system interfaced to a software running on a computer that enables measurement of impedance response of the system.
    }
    \label{fig_expt_system}
\end{figure*}

\section{Supplementary Note 1:}
\subsection*{Experimental observations of performance of acoustofluidic system}

\begin{figure*}[h!]
    \centering
    \includegraphics[width=1\linewidth]{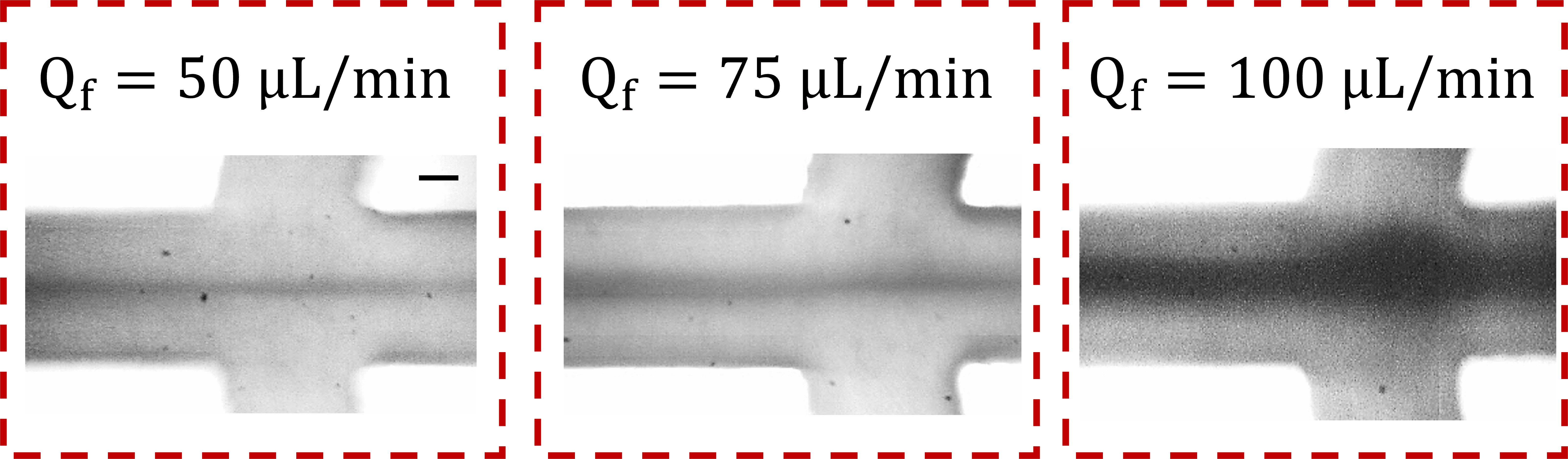}
    \caption{\textbf{Experimentally observed focusing band widths under acoustic forcing.} Experimental snapshots of focusing band width of red blood cells along the centerline of the microchannel under acoustic standing waves, subjected to increasing imposed fluid flow rates. Increasing fluid flow is associated with higher incoming flux of suspended red blood cells, leading to increasing width of focused band. Scale bar indicates $100 \mu$m.
    }
    \label{fig_bandwidth}
\end{figure*}

In order to determine the acoustophoretic performance of the system, the imposed fluid flow rates are varied over a range of values and the corresponding focusing bandwidth of red blood cells is evaluated using open-source image processing tools, \textit{ImageJ}. Experimental snapshots of the focused band of red blood cells has been presented in Fig. \ref{fig_bandwidth}, and the corresponding quantification has been presented in Fig. 2 of the Main Text.

\begin{figure*}[h!]
    \centering
    \includegraphics[width=1\linewidth]{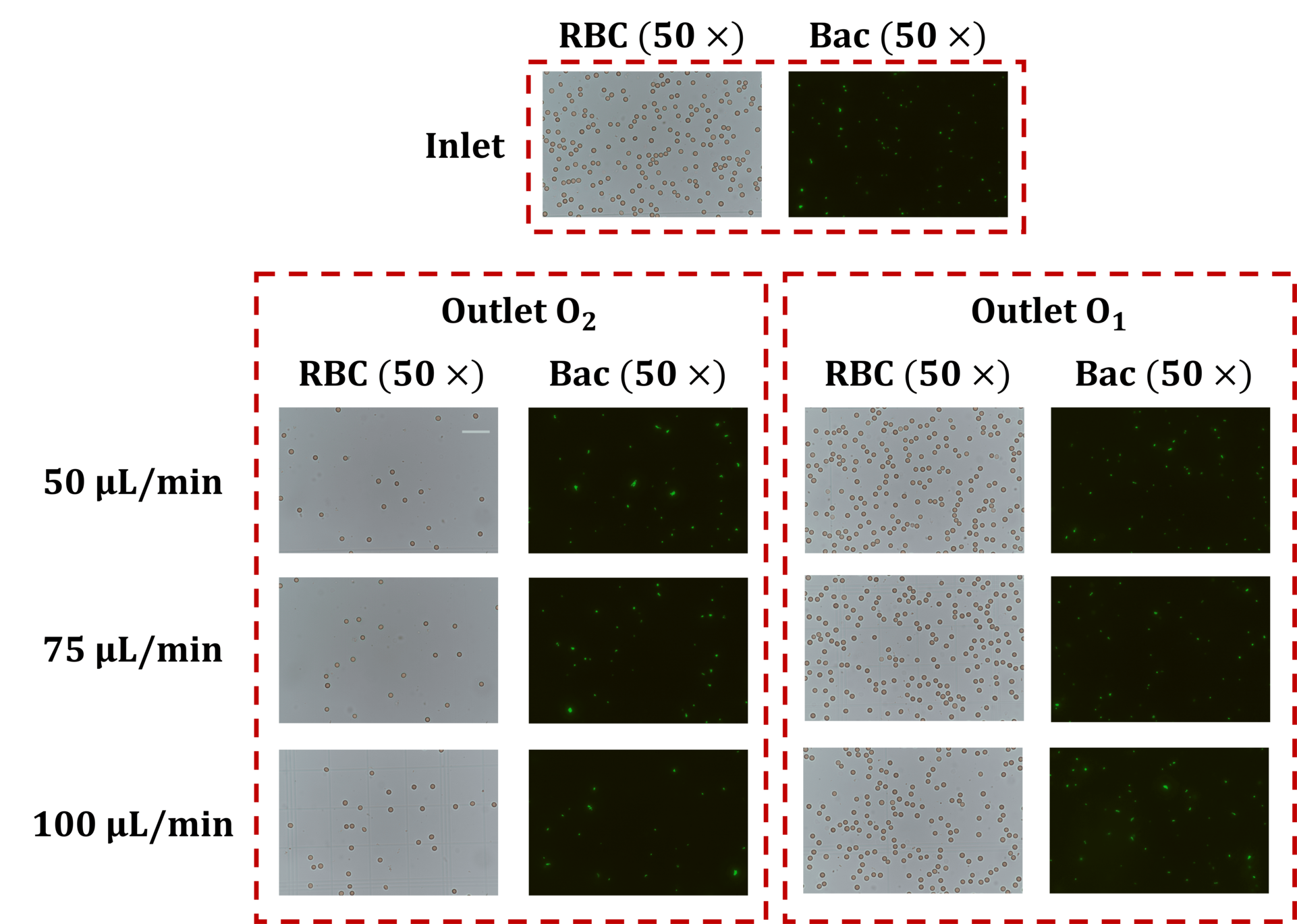}
    \caption{\textbf{Microscopy images of experimentally isolated fluid fractions.} Experimentally obtained microscopy images of red blood cells and bacterial cells corresponding to samples at device inlet, outlet $O_1$ (for RBC collection) and outlet $O_2$ (for bacteria collection). Red blood cells are observed under bright-field imaging module, while imaging of bacterial cells is performed under fluorescence imaging corresponding to FITC filter. Scale bar indicates $50 \mu$m.
    }
    \label{fig_outlet}
\end{figure*}

The fluid volumes extracted at outlets $O_1$ and $O_2$ of the acoustofluidic device are subsequently imaged under a microscope equipped with fluorescence imaging capabilities. Imaging of red blood cells is performed under bright-field imaging, while bacterial strains, being pre-labeled, are imaged under FITC (fluorescein isothiocyanate) fluorescence imaging filters. The corresponding experimentally obtained micrographs have been presented in Fig. \ref{fig_outlet}. 

\begin{figure*}[h!]
    \centering
    \includegraphics[width=1\linewidth]{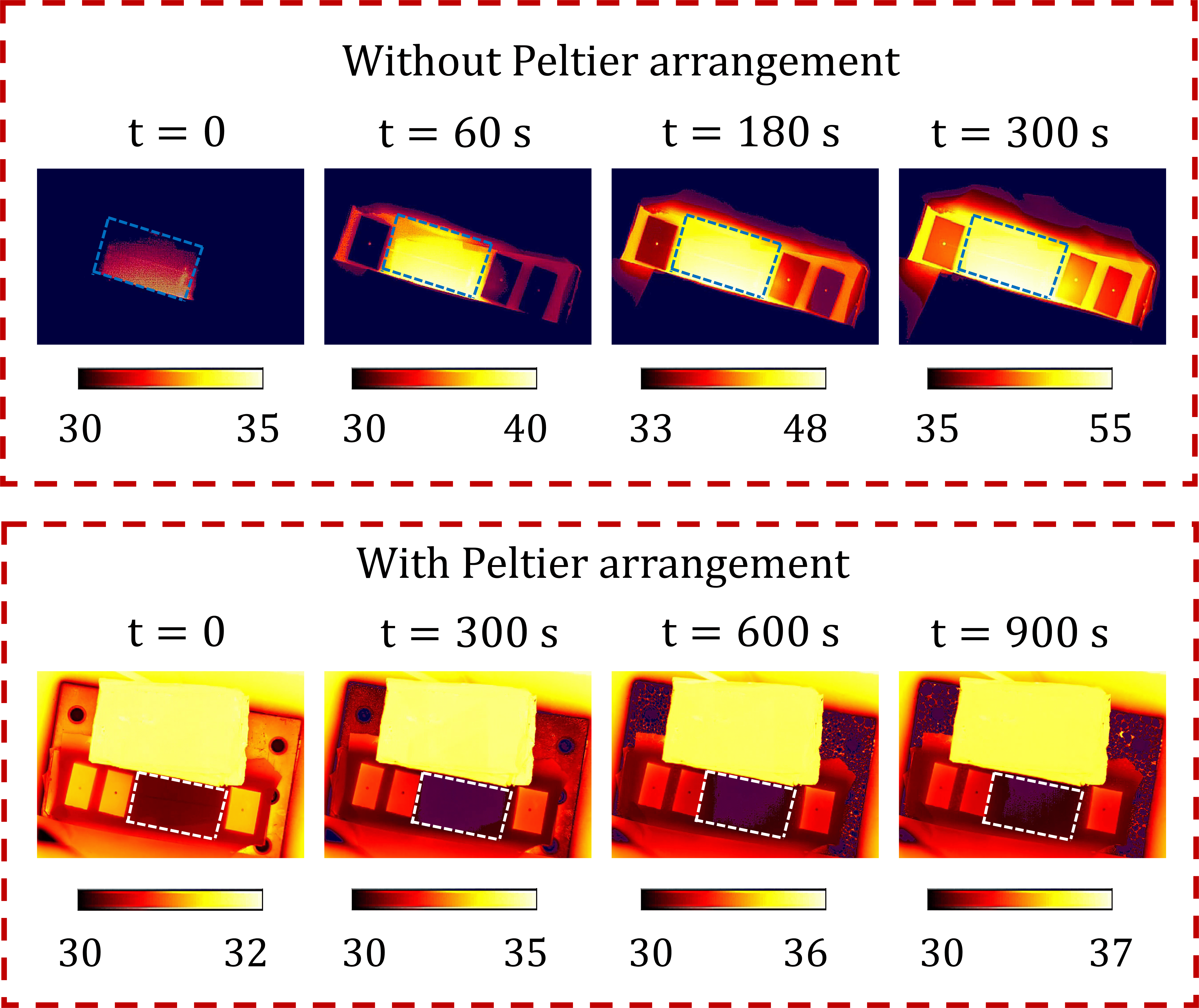}
    \caption{\textbf{Acoustothermal temperature rise of the separation microsystem using infrared imaging.} Temperature measurement of acoustofluidic system using infrared thermal imaging; the dotted areas of the images demarcate the microchannel region. In the absence of active cooling Peltier element, the temperature of the device is elevated by $\approx 25^o$C over a period of $5$ min of continuous ultrasonic actuation. Incorporation of Peltier cooling element, in contrast, enables maintenance of operating temperature rise $\approx 5^o$C over a prolonged duration of $15$ min of continuous excitation.
    }
    \label{fig_temperature}
\end{figure*}

The acoustofluidic-assisted isolation performance of the system is further influenced by acoustothermal temperature rise of the system arising due to continuous ultrasonic excitation. The temperature rise of the system may prove to be detrimental to the viability of suspended cells, which can significantly impact downstream detection. In addition, uncontrolled temperature rise of the system can also favor the growth of microbubbles, which can disrupt the centerline focusing of red blood cells and significantly reduce the purity of recovered fluid samples at the bacterial outlet. These observations have been presented in the Supplementary Video 3. This mandates the usage of an active cooling element that can enable maintenance of temperature of the acoustofluidic system to baseline levels over prolonged durations of time. Experimental measurement of temperature rise of the acoustofluidic system has been performed through infrared thermal imaging, and the corresponding results have been presented in Fig. \ref{fig_temperature}.

\section{Supplementary Note 2:}
\subsection*{Analytical model for acoustic impedance tuning of fluid medium}
In order to tune the acoustic impedance of the host fluid medium, phosphate saline buffer (PBS) is mixed with varying percentages of glycerol and the prepared blood is successively diluted using the resulting (Glycerol mixed into PBS) solutions. This further mandates the determination of material properties of the host fluid medium which is altered due to the addition of glycerol. We particularly focus on the intricacies involved in the determination of material properties of glycerol solutions. The density of the host fluid can be determined using \cite{volk_density_2018},

\begin{equation}
    \rho_l = \zeta \biggl[ \rho_w + \frac{\rho_{gl} - \rho_w}{1+\bigl( \frac{\rho_{gl}}{\rho_w} \bigr) \bigl( \frac{1}{w_{gl}} -1  \bigr)}  \biggr]
\end{equation}

where, $\rho_w$ and $\rho_{gl}$ denote the density of PBS and glycerol respectively, $w_{gl}$ is the mass fraction of glycerol added into PBS and $\zeta$ denotes the volume contraction factor which is empirically modeled as,

\begin{equation}
    \zeta = 1 + c_1 sin(w_{gl}^{1.31} \pi)^{0.81}
\end{equation}

where,$c_1 = 1.78 \times 10^{-6} T^2 - 1.82 \times 10^{-4} T + 1.41 \times 10^{-2} $ is an empirically derived function, dependent on temperature (in $^\circ C$). Similarly, the viscosity of (PBS+glycerol) mixture can be obtained using the relation (\textbf{cite papers}),

\begin{equation}
    \mu_l = \mu_w^\alpha \mu_{gl}^{(1-\alpha)}
\end{equation}

where, $\mu_w$ and $\mu_{gl}$ denote the viscosity of PBS and glycerol respectively, and $\alpha$ is a parameter determined using,

\begin{equation}
    \alpha = 1 - w_{gl} + \frac{c_2 c_3 w_{gl} (1-w_{gl})}{c_2 w_{gl} + c_3 (1-w_{gl})}
\end{equation}

where, $c_2 = 0.705 -0.0017T $ and $c_3 = (4.9+0.036T) (0.705 -0.0017T)^{2.5}$ are empirically defined functions of temperature (in $^\circ C$ ). The compressibility of the solution can be determined directly using mixture theory ,

\begin{equation}
    \kappa_l=\kappa_{gl} \phi_{gl} + \kappa_w (1 - \phi_{gl})
\end{equation}

where, $\kappa_w$ and $\kappa_{gl}$ denote the adiabatic compressibility of PBS and glycerol respectively.

Employing the model proposed in \cite{atkinson_acoustic_1992}, the effective dispersion relationship for a dense suspension is given by,

\begin{equation}
    k_{eff}^2 = \biggl( \frac{\omega^2}{\kappa_{mix}}\biggr) \biggl[  \frac{(A + i\omega B )\rho_{mix} + i \omega \rho_{RBC} \rho_l (1-\phi_{RBC})}{A + i\omega B + i\omega \rho^* (1-\phi_{RBC})} \biggr]
\end{equation}

where, the parameters $\rho_{mix}$ and $\kappa_{mix}$ are the values obtained from mixture theory , $\omega$ is the angular frequency of actuation, $\rho_{RBC}$ and $\rho_l$ denote the density of the red blood cell and host liquid respectively, $\phi_{RBC}$ denotes the volume fraction of red blood cells in suspension, and the parameters $(A,B,\rho^* )$ are functionally defined as,

\begin{align}
    A = \frac{9 \mu_l}{2 a^2} \biggl( f(\phi_{RBC} + \frac{a}{\delta_v})  \biggr) \\
    B = \rho_l \biggl( f_v(\phi_{RBC}) + \frac{9}{4} \biggl( \frac{\delta_v}{a} \biggr)   \biggr)\\
    \rho^* = \rho_{RBC} (1 - \phi_{RBC}) + \rho_l \phi_{RBC}
\end{align}

These parameters are further dependent on two functional dependencies, which are modeled as, 

\begin{align}
    f(\phi_{RBC}) = \frac{1}{(1 - \phi_{RBC})^{2.65}} \\
    f_v(\phi_{RBC}) = 0.5(1 + 3.32 \phi_{RBC})
\end{align}

where, $\delta_v = \sqrt{2 \mu_l /\rho_l \omega}$ refers to the viscous boundary layer thickness, and, $a$ refers to the particle radius. It should be noted that in this physiologically relevant study, the red blood cells constitute the dense phase owing to their significantly large numbers, while bacterial cells, being fewer in number and much smaller sizes, still constitute a dilute suspension and do not significantly influence the material properties of the suspension. The effective speed of sound in the suspension is given by,

\begin{equation}
    c_{eff} = \frac{\omega}{Re(k_{eff})}
\end{equation}

\begin{figure*}[h!]
    \centering
    \includegraphics[width=1\linewidth]{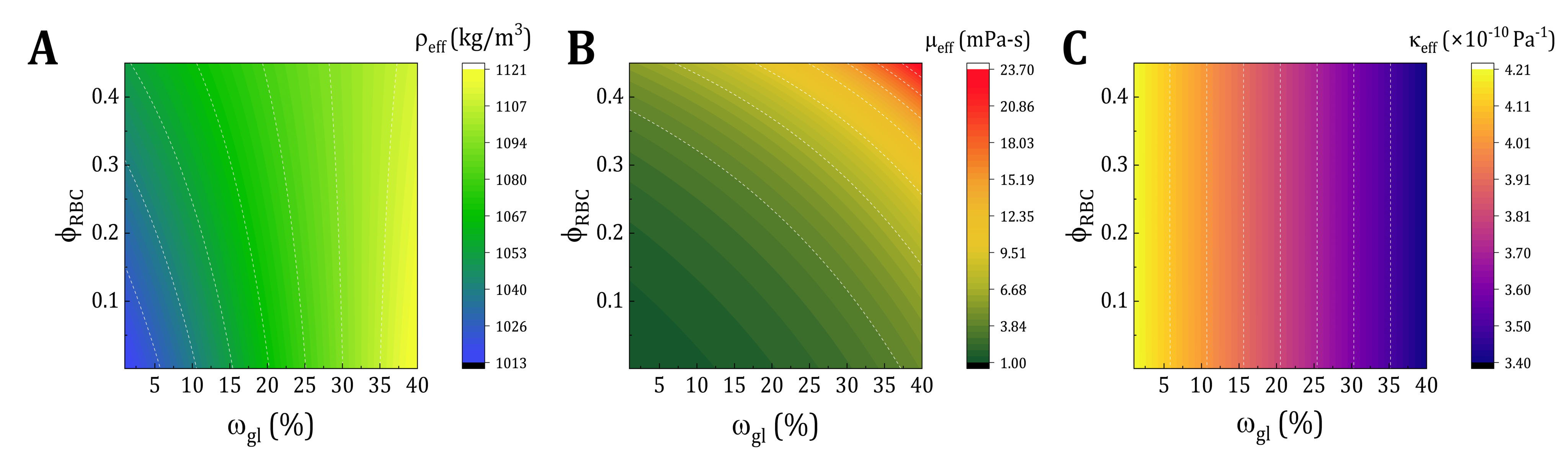}
    \caption{\textbf{Acoustic impedance tuning of fluid medium.} Contour plots illustrating the effective material properties of fluid, namely, A) density, B) viscosity and C) isentropic compressibility with variations in volume fractions of suspended red blood cells ($\phi_{RBC}$) and added glycerol ($\omega_{gl}$). The overlaid isocontour lines depict the non-trivial dependence of these material properties on the volume fraction of the inclusions in the fluid medium. 
    }
    \label{fig_medium_properties}
\end{figure*}

In addition, the effective viscosity of a dense suspension can be computed using the Krieger-Dougherty relationship (\cite{gorb_finite_2014}, \cite{nath_flow_2022}),

\begin{equation}
    \mu_{eff} = \mu_l \biggl( 1 - \frac{\phi_{RBC}}{\phi_{max}}  \biggr)^{-2.5 \phi_{max}}
\end{equation}

where, $\phi_{max}$ denotes the maximum packing fraction of dense suspension and is considered as $\phi_{max}=0.77$ for deformable RBCs in this study . The effective material properties of dense suspensions of RBCs in different host fluids have been presented as contour plots in Fig. \ref{fig_medium_properties}.

For a resonant one-dimensional standing wave in an ultrasonically actuated microchannel, the primary acoustic radiation force acting on a particle due to wave-particle interaction is given by (\cite{bruus_acoustofluidics_2012}),

\begin{equation}
    |F_R| = 4\pi a^3 \langle E_{ac} \rangle k_{eff} \phi_{ac, eff} sin(2 k_{eff} y)
\end{equation}

where, $\langle E_{ac} \rangle$ denotes the acoustic energy density in the microchannel, and $\Phi_{ac, eff}$ represents the effective acoustic contrast factor of the suspended objects in the effective fluid medium,

\begin{align}
    \Phi_{ac, RBC} = \frac{5\rho_{RBC} - 2 \rho_{eff}(\phi_{RBC})}{2\rho_{RBC} + \rho_{eff}(\phi_{RBC})} - \frac{\kappa_{RBC}}{\kappa_{eff}(\phi_{RBC})} \\
    \Phi_{ac, Bac} = \frac{5\rho_{Bac} - 2 \rho_{eff}(\phi_{RBC})}{2\rho_{Bac} + \rho_{eff}(\phi_{RBC})} - \frac{\kappa_{Bac}}{\kappa_{eff}(\phi_{RBC})} 
\end{align}

where, $\rho_{eff}(\phi_{RBC})$ and $\kappa_{eff}(\phi_{RBC})$ denote the effective density and compressibility of the dense fluid medium and is implicitly dependent on the volume fraction of red blood cells in suspension.

In the next development, we evaluate the acoustic contrast factor of both RBC and bacterial cells, under varying concentrations of glycerol and RBC. This is an important step, as arbitrary tuning of acoustic impedance by addition of large percentages of glycerol can lead to inversion of signs of acoustic contrast factor for RBCs, thus preventing them from aggregating at the channel center and their subsequent separation. Addition of glycerol is also accompanied by increase in effective viscosity of the fluid medium, thus damping the acoustic pressure amplitude and resulting in smaller acoustophoretic forces on RBCs. On the other hand, lower percentages of glycerol may not result in effective suppression of acoustic radiation forces acting on bacterial cells. Thus, an optimal range of glycerol percentages exist has been identified for tuning the acoustic impedance of the suspension.

\section{Supplementary Note 3:}
\subsection*{Theoretical framework and numerical model}

In order to develop a physical understanding of the spatiotemporal evolution of the volume fraction of larger blood components, as well as to study the hydrodynamic forces experienced by bacterial cells, a simplified three-dimensional numerical model is developed. This model is developed on the basis of diffusive flux model (\cite{kumar_analysis_2026}, \cite{yadav_modeling_2024}, \cite{yadav_accurate_2023}) and incorporates the volume-fraction dependent spatial variation of material properties, which in turn, enables capturing of the spatiotemporal parameters of the phenomenon. The use of a continuum model is justified for the current problem owing to the fact that the characteristic dimensions of the particles forming the dispersed phase (RBC and bacteria) is much smaller as compared to the characteristic dimension of the microchannel.

The spatiotemporal evolution of the hydrodynamic field is obtained by solving the governing equations of balance of mass and momentum,

\begin{equation} \label{continuity_eqn}
\frac{\partial \rho}{\partial t} + \nabla \cdot (\rho \vec{u}) = 0
\end{equation}

\begin{multline} \label{momentum_eqn}
\frac{\partial (\rho \vec{u})}{\partial t} + \nabla \cdot ((\rho \vec{u})) \vec{u}) = -\nabla p + \nabla \cdot \biggl[ \mu \biggl( (\nabla \vec{u}) + (\nabla \vec{u})^T   \biggr)   \biggr] + \vec{F}_{ac} + f_h \vec{F}_{reaction} + \vec{F}_{flux}
\end{multline}

The symbols $\rho, \mu$ denote the effective density and viscosity of the fluid medium at a given point within the domain, respectively. The terms $\vec{F}_{ac}$, $\vec{F}_{reaction}$ and $\vec{F}_{flux}$ denote the acoustic body force density, the reaction force density acting on fluid medium due to acoustophoretic migration of suspended particles, and the force density due to particle flux, respectively, while $f_h$ denotes the hindering function. In order to obtain a closure for the governing set of equations, the dominant forces need to be explicitly modeled using the relevant parameters. It should be noted that, while both the host fluid as well as the overall suspension containing RBCs and bacteria can be assumed to be largely incompressible, the spatiotemporal evolution of the volume fraction of larger blood components results in evolving distribution of material properties across the domain, which in turn, necessitates the formulation of the governing equations in conservative form.

The acoustic body force density acting on the fluid medium is a direct consequence of the time-averaged physical quantities arising due to the products of the acoustic field variables. While this force has been modeled using Nyborg streaming formulation in many studies, it has been shown in recent studies (\cite{vanneste_streaming_2011}, \cite{riaud_influence_2017}) that this forcing term can be decomposed into a term consisting of the gradient of the Lagrangian which does not involve any dissipative mechanisms, and another term that primarily depends on viscous dissipation (assuming isentropic conditions) and is responsible for the generation of acoustic streaming phenomenon in the fluid medium.

\begin{equation}
\vec{F}_{ac} = \frac{\biggl(  \mu_B + \frac{4 \mu}{3} \biggr) \omega^2}{\rho c^4} \bigl \langle  p_{ac} \vec{V}_{ac}  \bigr \rangle
\end{equation}

where, $\mu_B$ denotes the bulk viscosity of the fluid medium, while $p_{ac}$ and $\vec{V}_{ac}$ denote the amplitudes of the acoustic pressure and acoustic velocity fields, respectively. This forcing term enables physical capturing of the spatiotemporal evolution of acoustic streaming velocity fields across the region of investigation.

When a fluid medium confined within a microchannel is irradiated with ultrasonic waves corresponding to resonant conditions, periodically-spaced acoustic pressure nodes and antinodes are generated within the fluid medium. When the actuation mode is primarily set to half-wave resonant conditions, acoustic pressure nodes are developed at the center of the microchannel. Particles with a positive contrast factor ($\Phi_{ac}>0$) are driven towards the acoustic pressure nodal regions, under the influence of primary acoustic radiation forces (PARF). During acoustophoretic migration, particles exert a reactionary force on the fluid medium, which forms the origin of the aforementioned reaction forces on effective fluid. This force can be modeled by considering the local concentration field of suspended particles and the acoustophoretic radiation force acting on a single compressible particle (\cite{bruus_acoustofluidics_2012}),

\begin{equation}
\vec{F}_{reaction} = \biggl( \frac{3 \phi_p}{4 \pi a^3}  \biggr) \vec{F}_R = 3 \phi_p (k \langle E_{ac} \rangle \Phi_{ac}) sin(2ky) \hat{e}_k
\end{equation}

where, $\phi_p$ denotes the local dimensionless volume fraction. The term $a$ represents the characteristic dimension of a particle in the suspended phase; for red blood cells, an equivalent radius based on equating the volume of a red blood cell to a perfect sphere, has been considered. Additional terms involving $k$ denotes the wavenumber in the fluid at the actuation frequency, while $\langle E_{ac} \rangle$ denotes the spatially-averaged acoustic energy density in the fluid medium. The term $\Phi_{ac}$ denotes the acoustic contrast factor of the suspended particle; this property is dependent on differences in density and compressibility of the suspended particle with respect to the host fluid, and will be discussed in greater details in the upcoming sections. $\hat{e}_k$ denotes the unit vector along the direction of establishment of standing wave and is considered to be along the width of the microchannel for the problem under investigation. The hindering function is given by, 

\begin{equation}
f_h = \biggl( \frac{\mu_0}{\mu}  \biggr) (1 - \phi_{avg})^2
\end{equation}

Here, $\mu_0$ denotes the viscosity of the host fluid medium (without any particles), while $\phi_{avg}$ refers to the average volume fraction of suspension, respectively. It should be noted that, in addition to acoustic primary radiation forces, the suspended particles are also subjected to acoustic secondary interaction forces due to the occurrence of multiple scattering of acoustic waves among the particles forming the suspended phase (\cite{sepehrirahnama_acoustofluidics_2022}, \cite{silva_acoustic_2014}). However, such secondary interaction forces are neglected in this study owing to a number of considerations. First, when the larger blood cells are uniformly distributed along the microchannel, the magnitude of secondary interaction forces is several orders of magnitude smaller than the primary acoustic radiation forces (\cite{sepehrirahnama_acoustofluidics_2022}, \cite{silva_acoustic_2014}). Second, when the larger blood components have been acoustically focused along the center of the microchannel, any larger blood cell lying inside the concentrated region is symmetrically subjected to secondary interaction forces along all directions which eventually nullify each other. This leads to the observation that secondary interaction forces have non-zero values only for cells lying at the periphery of the acoustically concentrated band; these cells constitute only a miniscule volume as compared to the total number of cells. Attributed to these physical observations, the influence of acoustic secondary interaction forces can be safely neglected in the formulation.

The particle-flux induced force density arises out of local crowding effects due to acoustophoretic migration and concentration of larger blood components, which is also accompanied by a local change in viscosity of the fluid medium (\cite{yadav_modeling_2024}, \cite{yadav_accurate_2023}). This force is modeled as,

\begin{equation}
\vec{F}_{flux} = - \nabla \cdot (\rho m_p (1-m_p) \vec{u}_s \otimes \vec{u}_s)
\end{equation}

where, $m_p$ denotes the local mass fraction of the suspended phase, $\vec{u}_s$ denotes the slip velocity of the particle with respect to the host fluid, and $\otimes$ indicates the outer product of the two operands. The slip velocity, in turn, is related to the local particle flux according to the relation,

\begin{align}
\vec{u}_s \phi_p (1-m_p) = \frac{\vec{J}_p}{\rho_p} = - \biggl[  \phi_p D_\phi \nabla (\overline{\gamma} \phi_p) + \phi_p^2 \overline{\gamma} D_\mu \nabla (log \mu) \biggr] + f_h \phi_p \vec{u}_R 
\end{align}

Here, $\vec{J}_p$ refers to the local particle flux vector, $\rho_p$ denotes the density of the particle phase (RBC in this case), $\overline{\gamma}$ denotes the local shear rate experienced by the particle, and $\vec{u}_R$ refers to the acoustophoretic mobility obtained by balancing the primary acoustic radiation force against the Stokes' drag on a single particle. The particle-flux induced force density has three major components (\cite{kumar_analysis_2026}): the first contribution arises out of collisions due to local crowding effects, the second contribution arises out of particle interactions due to local increase in effective viscosity of fluid, the third contribution arises out of hindering effect of surrounding particles to the acoustophoretic mobility of a given particle. The local shear rate for Poiseuille flow in a rectangular microchannel, in turn, can be evaluated using,

\begin{equation}
\overline{\gamma} = \frac{\gamma_y^2 + 0.67\gamma_z^2}{\sqrt{\gamma_y^2 + \gamma_z^2}}
\end{equation}

where, $\gamma_y = \partial u_x / \partial_y$ and, $\gamma_z = \partial u_x / \partial_z$, with $u_x$ being the local velocity of the fluid along the axial direction of imposed fluid flow, while $y$ and $z$ refer to the orthogonal directions, transverse to the direction of fluid flow.

In order to time-advance the concentration field of red blood cells as a result of acoustophoretic migration, a transport equation for the dimensionless volume fraction is formulated,

\begin{equation} \label{species_transport_eqn}
\frac{\partial \phi_p}{\partial t} + \nabla \cdot (\vec{u} \phi_p) = \nabla \cdot \vec{J}
\end{equation}

where, the transport due to advection is accounted for by the second term on the left hand side of the equation, while, $\vec{J}$ refers to the total particle flux arising out of diffusive and acoustophoretic contributions. In order to prevent spurious, unphysical values of the volume fraction that may be generated and propagated as a part of the numerical solution, a proper rescaling of the volume fraction is performed using, 

\begin{equation}
\phi = \phi_0 e^s
\end{equation}

where, $s$ is the rescaled variable denoting the volume fraction, while $\phi_0$ is a scale for the volume fraction which can be considered as the average volume fraction of the suspension.

The governing set of equations, Eq. \ref{continuity_eqn}, \ref{momentum_eqn} and \ref{species_transport_eqn} are solved simultaneously using a commercial finite element solver, COMSOL Multiphysics 6.0. The spatial evolution of material properties and the associated forcing terms are evaluated dynamically by defining these quantities under \textit{Variables} node of the model. The fluid flow equations are solved using the \textit{Laminar Flow} module by including the relevant forcing terms as \textit{Volume Force} within the domain of simulation. The background fluid flow is imposed by specifying an \textit{Inlet} boundary condition on one end of the domain, and an \textit{Outlet} boundary condition with zero pressure at the other end; the pressure difference across the two ends $\Delta p$ is varied till the flow rate at the outlet coincides with experimentally imposed flow rates. A limiting velocity formulation is implemented along the vibrating walls of the microchannel, which enables us to circumvent the explicit modeling of the thin viscous boundary layer formed at the vibrating walls. The species transport equation is solved using the \textit{General Form PDE} module by defining the relevant flux contributions. The properties of the host fluid medium consisting of PBS spiked with varying glycerol percentages is analytically computed using in-house routines developed in MATLAB, and the variations of material properties (density, viscosity and isentropic compressibility) are then imported into the finite element model using file-handling procedures. A mesh convergence study is performed, which enables us to set the optimal mesh element size in the bulk of the fluid as, $h_{mesh} = \lambda/10$. Transient simulations, with intermediate write-out operations, are run to a total time equal to or exceeding the times required for complete acoustophoretic migration and subsequent achievement of steady volume fraction distribution at a downstream section of the microchannel. The relevant parameters for analysis are then extracted from the simulations and are post-processed using commercial plotting package, OriginPro 2024.

\subsection*{Theoretical scaling of acoustically focused bandwidth}

The larger haematocrits are driven towards the acoustic potential minima located at the center of the microchannel for a standing half-wave configuration by means of acoustic radiation forces. In contrast, strong crowding effects around the region of acoustic potential minima leads to greater collisions. This is further aggravated by the localized increase of viscosity associated with increased volume fraction due to acoustophoretic migration. The resultant acoustically-focused bandwidth is thus established at equilibrium, wherein the acoustic radiation forces on a single cell is counteracted by the shear-induced diffusive forces. This yields a theoretical scaling relationship given by,

\begin{equation}
    4\pi a^3 \langle E_{ac} \rangle k_{eff} \Phi_{ac, RBC} f_h(\phi_p) \sim 6\pi \mu_{eff} a^3 \overline{\gamma} \biggl[ D_\phi + D_\eta \biggl( \frac{2.5 \phi_p \phi_{max}}{\phi_{max} - \phi_p}  \biggr)  \biggr] \nabla \phi_p
\end{equation}

where, the symbols have their usual meaning as defined earlier, and the prefactor $2.5$ is introduced by the Krieger-Dougherty relationship. Introducing a theoretically predicted scale $w_b$ corresponding to the length scale over which the volume fraction varies, and in turn, to the width of acoustically focused bandwidth, the theoretical scaling relationship yields,

\begin{equation}
    w_b \sim \biggl( \frac{3\mu_{eff} Q}{2 \langle E_{ac} \rangle \omega \Phi_{ac, RBC}}  \biggr) \biggl(  \frac{\sqrt{w^2 + h^2}}{w^2 h^2} \biggr) \biggl( \biggl( \frac{\phi_p Re[c_{eff}]}{f_h(\phi_p)} \biggr) \biggl[ D_\phi + D_\eta \biggl( \frac{2.5 \phi_p \phi_{max}}{\phi_{max} - \phi_p}  \biggr)  \biggr]\biggr)
\end{equation}

which can be simplified as,

\begin{equation}
    w_b \sim \biggl( \frac{Q\mu_{eff}}{\omega \langle E_{ac} \rangle \Phi_{ac,RBC} } \biggr) g(d_{RBC},\phi,\phi_m,c_{eff},w,h)
\end{equation}

where, $g(d_{RBC},\phi,\phi_m,c_{eff},w,h)$ is a nonlinear function incorporating the effects of geometric dimensions of the microchannel, local and maximum volume fractions of haematocrits as well as the influence of dispersed phase on the effective speed of sound in the medium.

\begin{figure*}[h!]
    \centering
    \includegraphics[width=1\linewidth]{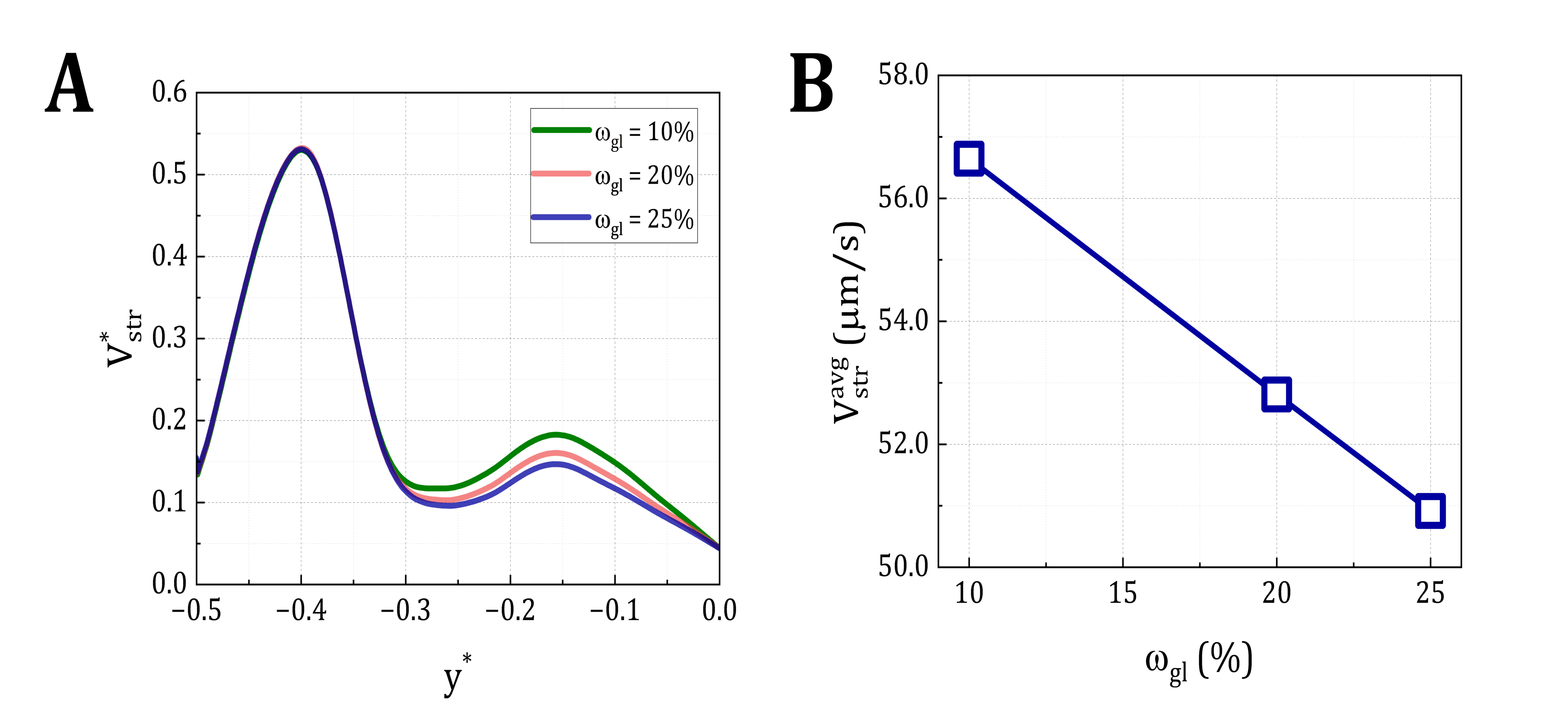}
    \caption{\textbf{Results of acoustic streaming distribution from numerical simulations.} A) Normalized acoustic streaming velocity magnitude in the transverse half-plane orthogonal to fluid flow; the streaming velocity is found to be marginally small close to the centerline of the microchannel and is amplified at a nondimensional distance $\approx 80\%$ of the channel width. The finite velocity recorded at the walls ($y^* = -0.5$) is attributed to the limiting velocity condition imposed on the vibrating boundaries of the domain. Variation of streaming velocity distribution with increasing volume fractions of glycerol is found to be minimal, B) Acoustic streaming velocity magnitude realized within the microchannel with increasing volume fractions of glycerol, at a constant volume fraction of red blood cells. Reduction in streaming velocity magnitudes can be attributed to higher damping effects due to increased viscosity of fluid medium, thus leading to a reduction in acoustic energy density of the system at a given frequency of actuation.
    }
    \label{fig_numerical_simulation}
\end{figure*}

\section{Supplementary Note 4:}
\subsection*{Influence of exposure of suspended cells to synergistic ultrasonic and hydrodynamic stresses}

In order to study the influence of exposure of RBCs and bacterial cells to synergistic hydrodynamic and ultrasound-mediated stresses, experimental evaluation of cell morphology was performed under high-resolution SEM imaging, and the results have been depicted in Fig. \ref{fig_SEM_imaging}.

\begin{figure*}[h!]
    \centering
    \includegraphics[width=1\linewidth]{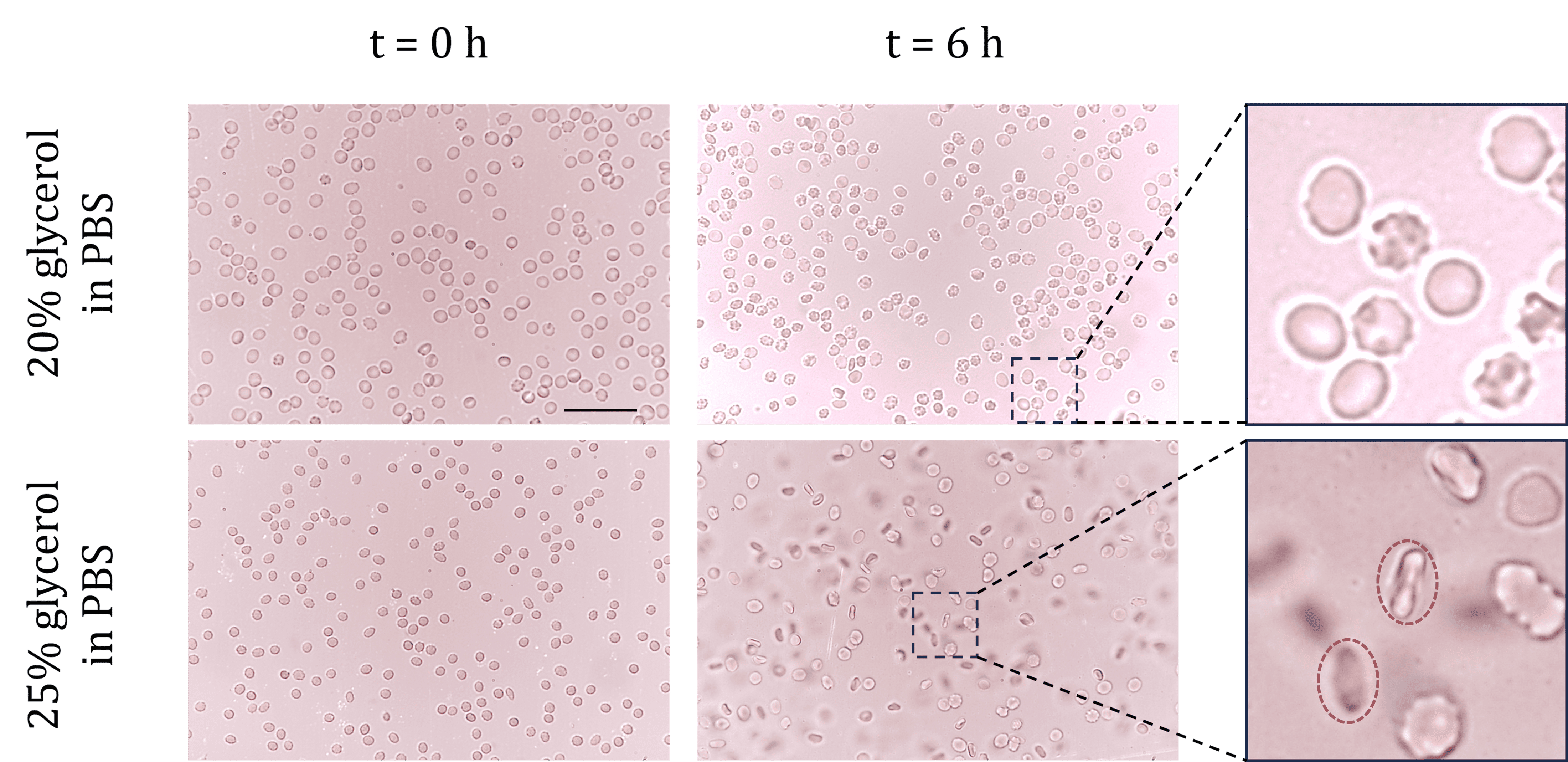}
    \caption{\textbf{Experimental images showing structural integrity of red blood cells.} Experimentally observed images of red blood cells suspended in two different concentrations of glycerol solutions over a period of 6 h. RBCs suspended in $20\%$ glycerol (in PBS medium) are observed to exhibit minimal distortion in morphology over prolonged durations. In contrast, structural integrity of RBCs is observed to be compromised in $25\%$ glycerol (in PBS medium), thus indicating possible haemolysis and downstream interference.
    }
    \label{fig_RBC_integrity}
\end{figure*}

\begin{figure*}[h!]
    \centering
    \includegraphics[width=1\linewidth]{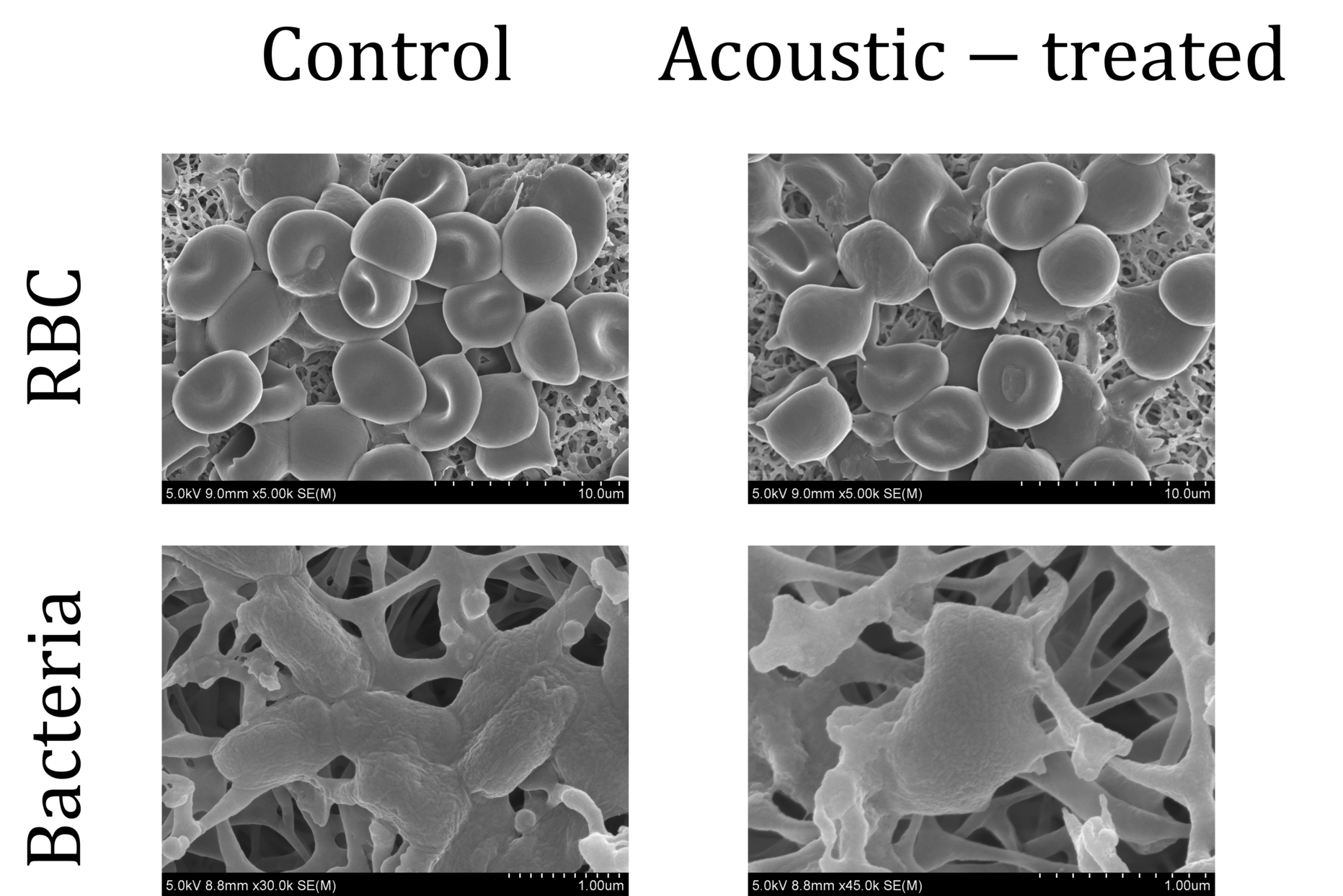}
    \caption{\textbf{Experimental images of red blood cells and bacterial cells obtained under scanning electron microscope.} Experimentally obtained SEM images of RBCs and bacterial cells corresponding to control (untreated) and acoustically-treated groups. SEM images reveal minimal distortions in morphology of the cells exposed to synergistic ultrasonic and hydrodynamic stresses in comparison to the control group, thus establishing the biocompatibility of the acoustofluidic isolation process.
    }
    \label{fig_SEM_imaging}
\end{figure*}

\section{Supplementary Note 5:}
\subsection*{Theoretical model for electrochemical impedance changes in detection module}

The presence of bacterial cells modifies the effective dielectric properties of the overall suspension. In addition, growth of bacteria in nutrient medium originates from bacterial metabolism, which results in the breakdown of large uncharged molecules present in the solution into smaller charged ions, with prominent ionic species being lactate and acetate ions. This, in turn, results in the variation of impedance realized at the electrode-electrolyte interface. In order to study the behavior of the impedance spectroscopy system over a range of frequencies, a theoretical model needs to incorporate these effects, subjected to different base properties of the host fluid medium. In this study, the effective medium properties have been modeled using Maxwell mixture theory (\cite{nasir_cells_2020}, \cite{asami_low-frequency_2014}). This model is largely applicable for bacterial concentrations $\phi_{Bac} \leq 0.1$, which holds true for our experimental realizations. The complex permittivity of a bacterial cell is given as,

\begin{equation}
\epsilon_{cell}^* = \epsilon_{mem}^* \biggl[  \frac{\epsilon_{cyto}^* + 2 \epsilon_{mem}^* + 2 \nu (\epsilon_{cyto}^* - \epsilon_{mem}^*)}{\epsilon_{cyto}^* + 2 \epsilon_{mem}^* - \nu (\epsilon_{cyto}^* - \epsilon_{mem}^*)}  \biggr]
\end{equation}

where, $\epsilon_{cell}^*$, $\epsilon_{cyto}^*$ and $\epsilon_{mem}^*$ represent the complex permittivities of the overall cell, the cytoplasm and cell membrane of a bacterial cell, respectively, while $\nu = (1 - (d_{mem}/R_c)^3)$ refers a nondimensional size ratio factor, with $d_{mem}$ and $R_c$ denoting the cell membrane thickness and characteristic radius of a bacterial cell. The complex permittivity for the $p$-th constituent is given by,

\begin{equation}
\epsilon_p^* = \epsilon_p + \biggl( \frac{\kappa_p}{j \omega \epsilon_0}  \biggr)
\end{equation}

where, $\epsilon_p$ and $\kappa_p$ denote the relative permittivity and conductivity of the constituent, and $\epsilon_0$ refers to the permittivity of free space, respectively. The overall complex permittivity of the medium is then given by,

\begin{equation}
\epsilon_{mix}^* = \epsilon_a^* \biggl[ 1 + \frac{3 \phi_{Bac} f_{cm}}{1 - \phi_{Bac} f_{cm}}   \biggr]
\end{equation}

Here, $\epsilon_a^*$ refers to the complex permittivity of the fluid medium without any bacterial cells, $\phi_{Bac}$ refers to the average volume fraction of bacterial cells in the suspension and $f_{cm}$ denotes the Claussius-Mossotti factor, given by,

\begin{equation}
f_{cm} = \frac{\epsilon_{cell}^* - \epsilon_{a}^*}{\epsilon_{cell}^* + 2 \epsilon_{a}^*}
\end{equation}

While Maxwell mixture model accounts for the effective dielectric properties of the medium, it does not give a straightforward relation to incorporate the changes in medium properties with increase in number concentration of bacteria due to growth. In addition, the phenomenon arising at the electrode-electrolyte interface needs to be incorporated separately. This is accounted for, by studying the growth kinetics of bacterial cells (\cite{brosel-oliu_impedimetric_2019}, \cite{gomez_microscale_2002}, \cite{smaluch_assessing_2023}, \cite{senn_growth_1994}). Specifically, starting from a given number of bacterial cells $N_0$, and subjected to a given doubling rate $\mu_{Bac}$, the number of bacteria at any later time can be estimated using a first-order growth kinetics equation.

\begin{equation} \label{bacterial_growth}
    \frac{dN}{dt} = \mu_{Bac} N
\end{equation}

The growth rate of bacterial cells, however, is not a constant and is indeed dependent on the substrate concentration available for metabolism and growth. This interdependence of bacterial growth rate on the substrate concentration can be modeled using,

\begin{equation}	\label{growth_rate}
\mu_{Bac} = \mu_{max} \biggl( \frac{S}{K_s + S}  \biggr)
\end{equation}

\begin{equation}	\label{substrate_consumption_rate}
\frac{dS}{dt} = \frac{-\mu_{Bac}}{K_{met}} X
\end{equation}

where, $\mu_{max}$ refers to the maximum growth rate of bacterial cells (dependent on strain of bacteria and medium of suspension), $S$ refers to the concentration of substrate medium, $K_s$ refers to the half-saturation constant of the substrate, and $K_{met}$ refers to the substrate consumption rate of bacterial cells, while $X$ refers to the dry-mass of bacterial cells at a given instant of time. The implicit dependence of the number of bacterial cells produced due to growth and the change in substrate concentration due to metabolism renders the system of equations, Eq. \ref{bacterial_growth}, \ref{growth_rate} and \ref{substrate_consumption_rate} to be coupled in nature. These equations can be solved simultaneously using a suitable finite-differencing scheme.

The growth of bacterial cells originates from bacterial metabolism, which in turn, releases additional ionic species in the medium, close to the electrode-electrolyte interface. The increase of these ionic species results in the alteration of Debye length at the electrode-electrolyte interface. In addition, increasing number concentration also modifies the effective permittivity of the medium. The resultant effect culminates in the modification of the double layer capacitance formed on the interface, which acts as another source of impedance for the overall system.

\begin{equation}
    \frac{d[i]}{dt} = +g_{[i]} X
\end{equation}

where, $[i]$ denotes the concentration of the $i$-th ionic species produced as a result of bacterial metabolism (in $mmol/g-DW h$; $g-DW$ refers to grams of dry weight of bacterial cells), and $X$ refers to the instantaneous dry weight of bacterial cells. Typical values of metabolic production of prominent ionic species have been studied in literature . The capacitance of the electrical double layer can be computed as,

\begin{equation}
    C_{dl} = \frac{\epsilon_{mix} \epsilon_0 A_{elec}}{\lambda_D}
\end{equation}

where, $\lambda_D$ denotes the Debye length and can be expressed as,

\begin{equation}
    \lambda_D  = \sqrt{\frac{\epsilon_{mix} \epsilon_0 R T}{2 F^2 [I]}}
\end{equation}

Here, $R$ denotes the universal gas constant ($JK^{-1} mol^{-1}$ and $T$ denotes the absolute temperature ($K$). The term $F$ denotes the Faraday constant ($C/mol$) and $[I]$ refers to the effective ionic strength ($mol/m^3$). It is worth reiterating that the increase in ionic strength, as a result of bacterial metabolism, renders the Debye length and the capacitance of electrical double layer to be a time-dependent parameter, which plays a crucial role in evaluation of impedance change of the system at different points of investigation over time.

For a series connection of impedances arising out of the impedance offered by the effective bacterial suspension and impedance due to the formation of electrical double-layer formation, the effective impedance can then be deduced as,

\begin{equation}
    \widetilde{Z} = \frac{1}{j \omega C_{dl}} + \frac{1}{j \omega \widetilde{\epsilon}_{mix} G}
\end{equation}

where, the parameter $G$ is a geometric constant depending on the configuration of the fabricated electrodes, and is given by, $G = (A_{elec}/\Delta x_{elec})$; $A_{elec}$ refers to the area of electrodes available for bacterial adhesion and transfer of charges while $\Delta x_{elec}$ refers to the spacing between the electrodes. Decomposing the complex permittivity of the effective mixture, we obtain,

\begin{equation}
    \widetilde{\epsilon}_{mix} = \epsilon_{mix} - \frac{j \kappa_{mix}}{\omega \epsilon_0}
\end{equation}

where, $\epsilon_{mix}$ and $\kappa_{mix}$ refer to the relative permittivity and conductivity of the effective medium, respectively, as deduced from Maxwell mixture model. Simplifying the expression by rationalization and decomposition into real and imaginary parts yield the following,

\begin{equation}
    Re(\widetilde{Z}) = \frac{\kappa_{mix}(\omega \epsilon_0 \epsilon_{mix} G + \omega \epsilon_0 C_{dl}) - \epsilon_0 \epsilon_{mix} \kappa_{mix}G}{\omega C_{dl} G [(\omega \epsilon_0 \epsilon_{mix})^2 + \kappa_{mix}^2]}
\end{equation}

\begin{equation}
    -Im(\widetilde{Z}) = \frac{\omega \epsilon_0 \epsilon_{mix}(\omega \epsilon_0 \epsilon_{mix} G + \omega \epsilon_0 C_{dl}) + \kappa_{mix}^2 G}{\omega C_{dl} G [(\omega \epsilon_0 \epsilon_{mix})^2 + \kappa_{mix}^2]}
\end{equation}

While a perfectly smooth electrode is accompanied by an impedance at the electrode-electrolyte interface given by, $Z_{dl}=(1/(j \omega C_{dl}))$, the imperfections on the surface of a real electrode introduces additional disparities. This is accounted for, by incorporating a Constant Phase Element (CPE) into the model, which modifies the impedance at the interface as, 

\begin{equation}
    Z_{int} = \frac{1}{(j \omega)^n Y_{dl}}
\end{equation}

where, $Y_{dl}$ refers to the admittance of a perfectly smooth electrode at the electrode-electrolyte interface. The value of $n$ is empirically determined from the slope of an experimentally obtained Nyquist plot at typically low frequencies ($f \leq 1000$ Hz). This gives the value of the impedance acting at the interface due to the formation of double layer. In addition, it should be noted that the increase in concentration of ionic species, as modeled using Eq. xx, further accounts for the time-dependent change in the impedance originating from the electrical double layer formation.\\

\begin{figure*}[h!]
    \centering
    \includegraphics[width=1\linewidth]{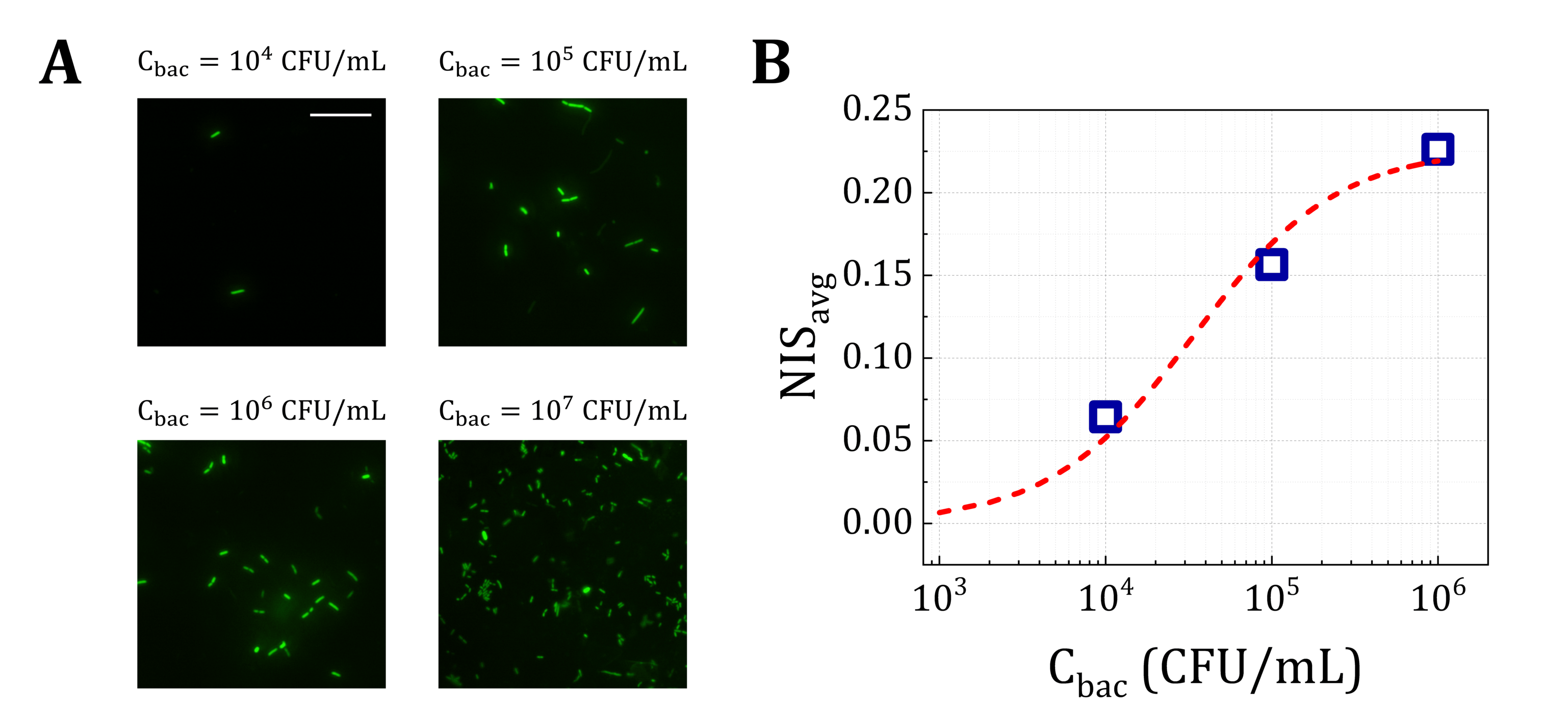}
    \caption{\textbf{Determination of level of detection for electrochemical impedance module.} A) Experimentally obtained micrographs of fluorescent \textit{E.coli} bacteria adhered on the surface of screen-printed electrodes, following introduction into the microfluidic detection module and subsequent washing and medium exchange. Increasing initial spiking concentrations is associated with greater number of adhered bacterial cells on electrode surface. Scale bar indicates $10 \mu$m, B) Evolution of normalized impedance signal (NIS) with varying initial concentrations of bacterial cells. A curve is fitted across the experimentally obtained NIS values using nonlinear fitting procedures; extrapolation of the fitted curve estimates a level of detection of the electrochemical impedance module to be $\approx 9.8\times10^3$ CFU/mL at $5\%$ level of change in impedance signal, while the value reduces to $\approx 2.0\times10^3$ corresponding to $1\%$ level of change in impedance signal.
    }
    \label{fig_LOD_calculation}
\end{figure*}

The overall electrical system response can be characterized by means of a series connection of complex impedances, consisting of two electrical impedance elements at either electrode-electrolyte interface ($Z_{int}$) connected with the impedance offered by the bulk medium ($Z_{bulk}$). This simplified equivalent circuit model enables us to capture the electrical response of the bacterial suspension over a range of frequencies, and investigate the evolution of the impedance response over different periods of time. It is worth reiterating that our method of electrochemical detection does not rely on any intermediate redox reactions, and is non-Faradaic in nature; the non-Faradaic nature of the process, combined with low initial bacterial concentrations (which closely emulates sepsis conditions) thus leads to the fact that typical circuit elements like charge-transfer resistance ($R_{ct}$) and Warburg impedance elements ($Z_W$), conventionally used in the widely-accepted Randles’ circuit are not incorporated in our equivalent circuit model. Nonetheless, the presence of bacterial cells and the production of metabolites at the electrode-electrolyte interface leads to a local increase in concentration of ionic species, thus altering the overall impedance of the system. An increase in change of impedance, above detectable limits, is the primary mechanism of bacterial detection in our proposed system.\\

\setlength{\tabcolsep}{10pt}
\renewcommand{\arraystretch}{1.0}
\begin{table*}
    \centering
    \begin{tabular}{c|c|c|c}
         \textbf{Parameter}&  \textbf{Symbol}&  \textbf{Value}& \textbf{Unit}\\
         \hline

         \textit{PBS medium }\cite{brown_density_2011, poon_measuring_2022}&  &  & \\
         Mass density&  $\rho_{w}$&  1005.0& kg/$m^3$\\
         Speed of sound&  $c_{w}$&  $1500$& m/s\\
         Dynamic viscosity&  $\mu_{w}$&  1.02& mPa-s\\
         \hline

         \textit{Glycerol }\cite{medina_visualization_2021, ferreira_viscosity_2017, ahmadi_investigation_2023, egas_speed_2021}&  &  & \\
          Mass density&  $\rho_{gl}$&  1255.0& kg/$m^3$\\
         Speed of sound&  $c_{gl}$&  $1925$& m/s\\
         Dynamic viscosity&  $\mu_{l}$&  598.0& mPa-s\\
         \hline
         
         \textit{Red blood cells }\cite{mishra_deformation_2014, toubal_acoustic_1999, soliman_separation_2017, li_acoustofluidic_2017}&  &  & \\
         Diameter&  $d_{RBC}$&  5.56& $\mu m$\\
         Mass density&  $\rho_{RBC}$&  1139.0& kg/$m^3$\\
         Compressibility&  $\kappa_{RBC}$&  $3.4\times10^{-10}$& Pa$^{-1}$\\
         \hline
         
         \textit{E.coli}\cite{yang_-vivo_2023, lewis_mass_2014, baldwin_growth_1995, gedge_minimizing_2014, li_acoustofluidic_2017, asami_low-frequency_2014, carstensen_passive_1967, holzel_non-invasive_1999}&  &  & \\
         Diameter&  $d_{Bac}$&  1.1& $\mu m$\\
         Length&  $l_{Bac}$&  2.0& $\mu m$\\
         Membrane thickness&  $d_{mem}$&  5.0& $nm$\\
         Mass density&  $\rho_{Bac}$&  1050.0& kg/$m^3$\\
         Compressibility& $\kappa_{Bac}$& $3.38\times10^{-10}$&Pa$^{-1}$\\
         Membrane relative permittivity& $\epsilon_{mem}^r$ & 12.0 ($\kappa_0 \leq 10^{-4}$ S/m) & $-$ \\
         Membrane relative permittivity&
         $\epsilon_{mem}^r$ & 34.0 ($\kappa_0 > 10^{-4}$ S/m) & $-$ \\
         Membrane conductivity&
         $\kappa_{mem}$ & $1\times10^{-7}$ & $S/m$ \\
         Cytoplasm relative permittivity& $\epsilon_{cyto}^r$ & 60.0 & $-$ \\
         Cytoplasm conductivity&
         $\kappa_{cyto}$ & $0.22$ & $S/m$ \\
         \hline
 
  \hline
    \end{tabular}
    \caption{Table containing material properties of fluid media and suspended cells.}\label{table1}
    \label{tab:my_label}
\end{table*}

\section{Supplementary Videos}
\begin{itemize}

\item{Acoustophoretic focusing of red blood cells at the center of the microchannel upon exposure to an ultrasonic standing wave under bright-field imaging, along with hydrodynamic vortical motion of bacterial cells driven by acoustic streaming in the transverse plane of the microchannel. Experiments have been performed at an input driving power of $P_{in} = 2.0$ W. Video corresponds to observations and results in Fig. 2. (WMV)}

\item{Acoustophoretic focusing of red blood cells at the center of the microchannel upon exposure to an ultrasonic standing wave under bright-field imaging, along with hydrodynamic vortical motion of bacterial cells driven by acoustic streaming in the transverse plane of the microchannel. Experiments have been performed at an input driving power of $P_{in} = 3.2$ W. (WMV). Higher acoustophoretic migration velocities are observed at larger input powers. Video corresponds to observations and results in Fig. 2.}

\item{Disruption in centerline acoustophoretic focusing due to nucleation and growth of microbubbles. In the absence of a cooling element, the acoustothermal temperature rise of the system leads to favorable growth of microbubbles which disrupt the acoustophoretically focused band of red blood cells and adversely affects the performance of the acoustofluidic system (WMV). Video corresponds to observations and results in Fig. 2.}

\item{Temporal fluctuations at high imposed fluid flow velocities results in subsequent leakage of hematocrits from the centerline towards the side outlets of the microchannel, thus lowering the purity of recovered fluid samples. Such fluctuations can arise due to inconsistencies in driving auxiliaries and/or development of back pressure at the central outlet due to accumulation of red blood cells, thus necessitating continuous extraction of hematocrits from the outlet (WMV). Video corresponds to observations and results in Fig. 2.}

\end{itemize}

\end{document}